\newif\ifarxiv
\arxivtrue
\ifarxiv
  \documentclass[sigconf,nonacm]{acmart}
\else
  \documentclass[sigconf,anonymous]{acmart}  %% CCS: DO NOT REMOVE
\fi
\usepackage{tikz}
\usetikzlibrary{positioning,arrows.meta}
\usepackage{acronym}
\usepackage{tcolorbox}
\providecommand{\bf}{\bfseries}%

\setcopyright{acmlicensed}
\copyrightyear{2018}
\acmYear{2018}
\acmDOI{XXXXXXX.XXXXXXX}
\acmConference[Conference acronym 'XX]{Make sure to enter the correct
  conference title from your rights confirmation email}{June 03--05,
  2018}{Woodstock, NY}
\acmISBN{978-1-4503-XXXX-X/2018/06}

\acrodef{DL}{Deep Learning}
\acrodef{SER}{Symbol Error Rate}
\acrodef{RFFI}{Radio Frequency Fingerprint Identification}
\acrodef{IQ}{In-Phase - Quadrature}
\acrodef{LO}{Local Oscillator}
\acrodef{CFO}{Carrier Frequency Offset}
\acrodef{RMS}{Root Mean Square}
\acrodef{NN}{Neural Network}
\acrodef{RF}{Radio Frequency}
\acrodef{SDR}{Software-Defined Radio}
\acrodef{DAC}{Digital-to-Analog Converter}
\acrodef{DC}{Direct Current}

\newtheoremstyle{findingstyle}
    {0pt}
    {0pt}
    {\normalfont}
    {0pt}
    {\bfseries}
    {. }
    {0.0em}
    {}
\theoremstyle{findingstyle}

\newtheorem{findinginner}{Finding}[section]
\newenvironment{finding}
{\begin{tcolorbox}[
    colback=gray!10,
    colframe=gray,
    arc=5pt,
    boxrule=1pt,
    left=0pt,
    right=0pt,
    top=0pt,
    bottom=0pt,
    left skip=0pt,
    right skip=0pt
]%
\begin{findinginner}}
{\end{findinginner}%
\end{tcolorbox}}

\graphicspath{{figures/}}

\newcommand{\dbrepo}{\href{https://anonymous.4open.science/r/DCoffsetAnalysis-DB15/}{\mbox{\nolinkurl{https://anonymous.4open.science/r/}}}\\\href{https://anonymous.4open.science/r/DCoffsetAnalysis-DB15/}{\mbox{\nolinkurl{DCoffsetAnalysis-DB15/}}}}
\ifarxiv
  \newcommand{\repofootnote}{\footnote{The code used for the analysis, the results generated for the paper, an excerpt of the measurements, and the list of the analyzed papers are available at \url{https://anonymous.4open.science/r/DCoffsetAnalysis-DB15/}.}}
  \newcommand{\opensciencesentence}{}
  \newcommand{\opensciencelist}{}
\else
  \newcommand{\repofootnote}{}
  \newcommand{\opensciencesentence}{Our changes are documented together with the code (Appendix~\ref{app:open_science}). }
  \newcommand{\opensciencelist}{ The complete list of papers and their classifications is publicly available (Appendix~\ref{app:open_science}).}
\fi

\begin{document}

\title{Is Your Radio Fingerprint Just a DC Offset? Then You Can Move It}

\ifarxiv
\author{Gabriele Oligeri}
\affiliation{%
  \institution{College of Science and Engineering, Hamad Bin Khalifa University}
  \city{Doha}
  \country{Qatar}}
\email{goligeri@hbku.edu.qa}

\author{Ingrid Huso}
\affiliation{%
  \institution{College of Science and Engineering, Hamad Bin Khalifa University}
  \city{Doha}
  \country{Qatar}}
\email{ihuso@hbku.edu.qa}

\author{Savio Sciancalepore}
\affiliation{%
  \institution{Eindhoven University of Technology}
  \city{Eindhoven}
  \country{Netherlands}}
\email{s.sciancalepore@tue.nl}

\renewcommand{\shortauthors}{Oligeri et al.}
\else
\author{Anonymous Author(s)}
\renewcommand{\shortauthors}{Anonymous Author(s)}
\fi

\begin{abstract}
Radio Frequency Fingerprint Identification (RFFI) techniques aim to identify a transmitter by its hardware imperfections, under the common assumption that a radio fingerprint is hard to forge. In this paper, we show that this assumption does not hold when the RFFI classifier relies on the Direct Current (DC) offset, i.e., the constant bias that the hardware of a direct-conversion transmitter adds to its signal, since the transmitter can move it at will. Using real-world measurements on twelve software-defined radios of the same model, we first show that the transmitter can be identified by measuring the DC offset from a single 2.8~ms frame, achieving a median accuracy of $0.9915$. We also show that, by injecting a constant bias of about 1.1\% of the full DAC scale into the transmitted samples, any transmitter can move its DC offset onto that of another transmitter, at no cost to the communication, both over a cable and over the air. Moreover, we re-implemented eighteen selected RFFI classifiers from the literature, and we show that sixteen of them (including eleven whose papers never mention the DC offset) can no longer identify a transmitter once it moves its DC offset, both on our radios and on a public dataset recorded with different radios. The attack loses its effect once the RFFI system removes the DC offset from every frame, but most classifiers experience a decrease in the classification accuracy. Overall, our work suggests that RFFI systems should explicitly remove the DC offset from the received signals to focus on hardware impairments that are more difficult to control by radio transmitters.
\end{abstract}




\maketitle

\section{Introduction}
\label{sec:intro}

\ac{RFFI} techniques enable the identification of wireless transmitters by exploiting distinctive signal characteristics introduced by imperfections in their hardware components~\cite{brik2008paradis}. Manufacturing tolerances cause nominally identical devices to introduce slightly different distortions into their transmitted signals, which can be measured and used to distinguish individual transmitters. Unlike conventional authentication mechanisms, \ac{RFFI} does not require the transmitter to explicitly provide identification credentials, making it particularly attractive for wireless devices with limited computational resources or without native support for cryptographic authentication~\cite{shen2022towards,smailes2025satiq}.

Early \ac{RFFI} techniques relied on handcrafted features extracted from specific hardware impairments, including, e.g., the \ac{CFO} and \ac{IQ} imbalance~\mbox{\cite{brik2008paradis,peng2019design,peng2020deep}}. More recently, the emergence of \ac{DL} has substantially changed this paradigm. \acp{NN} can learn discriminative features directly from raw \ac{IQ} samples or alternative signal representations, without requiring the explicit identification of the underlying hardware impairments~\cite{jian2020deep,merchant2018deep,riyaz2018deep,shen2022towards,smailes2025satiq,yu2019robust}. These techniques achieve high identification accuracy, even when distinguishing devices of the same model~\cite{jian2020deep,riyaz2018deep}. However, their effectiveness comes at the expense of interpretability, as the specific hardware characteristics that contribute to classification decisions are often unknown. 

Understanding which properties contribute the most to device identification is particularly relevant when \ac{RFFI} is employed for security purposes, since its use for identification relies on the assumption that a radio fingerprint is difficult to reproduce. This assumption has been challenged by a few studies, that reproduce selected impairments of a target device to impersonate it~\cite{danev2010attacks,albousayri2026replicating}, or that perturb the transmitted signal to prevent device tracking~\cite{givehchian2024practical,oligeri2026hideprint,irfan2025preventing}. However, these contributions establish neither the individual contribution of specific hardware impairments to the decisions of existing \ac{RFFI} classifiers, nor the extent to which a single impairment can be directly controlled by the transmitter. In this context, the \ac{DC} offset represents an interesting case for investigation. This impairment originates from imperfections in the analog components of direct-conversion radio architectures and introduces a constant displacement into the transmitted baseband signal. Although the DC offset is a known hardware impairment, its actual contribution to \ac{RFFI} classification, the possibility of deliberately modifying its value through digital signal processing at the transmitter, and the consequences of such manipulation for \ac{RFFI} classifiers have not been systematically investigated.

{\bf Contribution.} In this paper, we investigate the role of the DC offset in \ac{RFFI}, focusing on its discriminative capability, its controllability by the transmitter, and its influence on existing physical-layer identification techniques. To this aim, we conduct an extensive experimental campaign involving twelve software-defined radios of the same model, considering different modulation orders and both cabled and over-the-air transmissions. We further extend our investigation to eighteen selected \ac{RFFI} classifiers from the literature, which we evaluate both on our measurements and on a public dataset collected with radios of a different model. Furthermore, we analyze 923 published papers on RFFI and assess to what extent the DC offset is considered in existing research.\repofootnote{}
Our investigation provides several novel findings:

\begin{itemize}
    \item {\em The DC offset alone is highly discriminative for RFFI.} Through real-world measurements on twelve transmitters of the same model, we show that a simple statistical classifier relying exclusively on the DC offset achieves a median identification accuracy of $0.9915$ using a single frame of 2.8~ms. However, its discriminative capability decreases as the number of transmitters increases, limiting its effectiveness to a few tens of devices in the considered conditions.
    \item {\em A transmitter can deliberately modify its DC offset.} We demonstrate that, by adding a constant complex bias of about 1.1\% of the full scale to the transmitted samples, a transmitter can reproduce the DC offset of another transmitter, without modifying the radio hardware or degrading communication performance. The manipulation is effective both over a coaxial cable and over the air, allowing a transmitter to be identified as another device when using an RFFI classifier relying on this impairment.
    \item {\em Most of the evaluated \ac{RFFI} classifiers heavily depend on the DC offset, even when they do not explicitly consider it.} We selected and evaluated eighteen classifiers from the literature, and show that sixteen fail when the DC offset is modified. Notably, eleven of these classifiers do not mention the DC offset in their original publications. The remaining two remove the mean of their input, thereby eliminating the impairment. We obtain the same outcome on the public dataset ORACLE~\cite{sankhe2019oracle}, once the same channel is applied to all its recordings.
    \item {\em Removing the DC offset prevents the demonstrated manipulation, but substantially affects identification accuracy.} When the DC offset is removed from the received frames, the compensation no longer affects the evaluated RFFI classifiers. However, most classifiers experience a substantial reduction in identification accuracy, demonstrating that a significant part of their discriminative capability depended on this impairment.
    \item {\em The role and controllability of the DC offset are largely overlooked in existing \ac{RFFI} research.} We analyze 923 published papers on RFFI, and reveal that 80\% do not mention the DC offset, while 91\% of those discussing it as a hardware impairment treat it as an unmodifiable property of the transmitter. These observations indicate that the relevance of this impairment, as well as the possibility of deliberately modifying it, has received limited attention in the literature.
\end{itemize}

To the best of our knowledge, this work is the first that isolates a single hardware impairment, modifies it alone on the hardware, and measures to what extent existing \ac{RFFI} classifiers depend on it.

{\bf Roadmap.} The rest of the paper is organized as follows. Sect.~\ref{sec:related} reviews the related literature; Sect.~\ref{sec:background} introduces the DC offset; Sect.~\ref{sec:collection} describes our measurement setup and characterizes the DC offset of our transmitters; Sect.~\ref{sec:statid} evaluates the discriminative capability of the DC offset; Sect.~\ref{sec:compensation} presents and evaluates the compensation strategy; Sect.~\ref{sec:literature} evaluates the dependence of existing \ac{RFFI} classifiers on the DC offset; Sect.~\ref{sec:discussion} analyzes the literature, compares our technique with previous work, and discusses the limitations and the implications of our findings; and Sect.~\ref{sec:conclusion} concludes the paper.

\section{Related Work}
\label{sec:related}

Early RFFI techniques relied on handcrafted features extracted from specific hardware impairments~\cite{aziz2026chronicles}. For example, PARADIS~\cite{brik2008paradis} identifies IEEE 802.11 devices using five modulation errors, including the I/Q origin offset, i.e., the DC offset, and later approaches consider similar features from the constellation~\cite{peng2019design,peng2020deep}. Recent RFFI classifiers use \acp{NN} trained on the raw samples of the signal, or on a transformation of them~\cite{riyaz2018deep,merchant2018deep,jian2020deep,yu2019robust,shen2022towards,smailes2025satiq}, and the latest ones address their robustness, e.g., across domains and against devices never observed during training~\cite{zhao2024cross,xiao2026cross,wang2026robust,su2026prototype}. However, limited attention has been devoted to identifying the hardware impairments exploited by these classifiers. 
Jing et al.~\cite{jing2025investigation} investigate the contribution of power amplifier characteristics, while Tang et al.~\cite{tang2024causal} analyze the features that influence classification decisions. Neither contribution explicitly isolates the role of the DC offset.

A few studies have investigated the manipulation of radio fingerprints to impersonate other transmitters. Danev et al.~\cite{danev2010attacks} demonstrate physical-layer impersonation against PARADIS~\cite{brik2008paradis}, by reproducing the \ac{CFO} and I/Q origin offset of a target IEEE 802.11 device. Their technique achieves an impersonation success rate of approximately $0.40$, which increases to $0.98$ when also reproducing the average phase error. However, their manipulation of the I/Q origin offset relies on constellation scaling, which modifies its relative magnitude without independently controlling its phase, as further discussed in Sect.~\ref{sec:discussion}. More recently, Albousayri and Hamdaoui~\cite{albousayri2026replicating} demonstrate the impersonation of a Bluetooth device without knowledge of the target classifier. They estimate and reproduce eight hardware impairments, including both components of the DC offset, using an unsupervised \ac{NN} and a different radio transmitter. Although these contributions demonstrate that radio fingerprints can be reproduced, they do not establish the individual contribution of the DC offset to classification decisions.
Finally, Sankhe et al.~\cite{sankhe2019oracle} deliberately configure the DC offset and I/Q imbalance of their radios to improve device identification, without investigating the implications of reproducing these characteristics.

Other contributions investigate fingerprint manipulation to prevent device tracking. Givehchian et al.~\cite{givehchian2024practical} consider several obfuscation strategies for Bluetooth devices, including the randomization of DC leakage, but experimentally evaluate only the manipulation of the \ac{CFO}. HidePrint~\cite{oligeri2026hideprint} injects noise into the transmitted signal to prevent identification, while Irfan et al.~\cite{irfan2025preventing} achieve a similar objective through low-power jamming. These techniques demonstrate that radio fingerprints can be altered to prevent identification, but do not investigate the contribution of individual hardware impairments to classifier performance.

\section{Background: The DC Offset}
\label{sec:background}

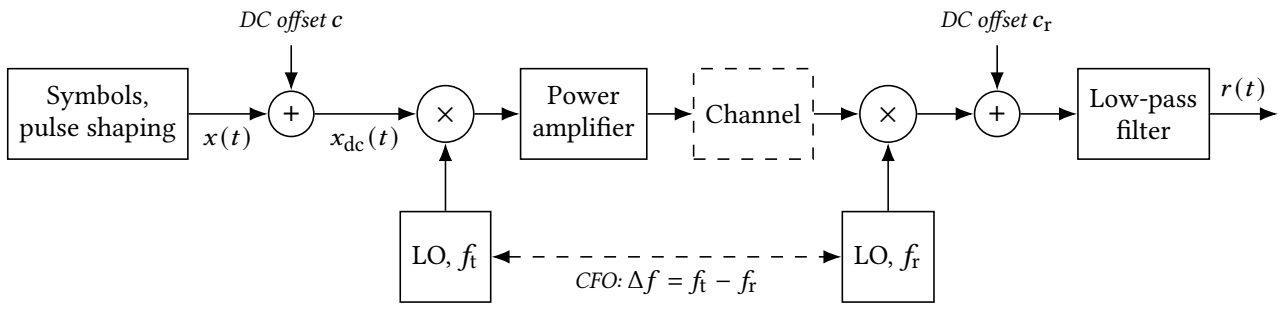
\begin{figure}[t]
 \centering
 \resizebox{\columnwidth}{!}{% Radio link with the DC offset of the transmitter and of the receiver, each drawn as a constant
% entering an adder (before the mixer of the transmitter, after the one of the receiver), and the CFO.
% Requires tikz with positioning and arrows.meta (loaded in main.tex).
% Drawn wider than a column: main.tex scales it to \columnwidth with \resizebox.
\begin{tikzpicture}[font=\footnotesize, >={Latex[length=1.6mm]},
  blk/.style={draw, align=center, minimum height=8mm, inner sep=3pt},
  mix/.style={draw, circle, inner sep=0pt, minimum size=5mm},
  add/.style={draw, circle, inner sep=0pt, minimum size=4mm},
  par/.style={font=\scriptsize\itshape, align=center}]

% transmitter
\node[blk] (bb) {Symbols,\\pulse shaping};
\node[add, right=7mm of bb] (atx) {$+$};
\node[mix, right=9mm of atx] (mtx) {$\times$};
\node[blk, right=4mm of mtx] (pa) {Power\\amplifier};
% channel
\node[blk, dashed, right=4mm of pa] (ch) {Channel};
% receiver
\node[mix, right=4mm of ch] (mrx) {$\times$};
\node[add, right=5mm of mrx] (arx) {$+$};
\node[blk, right=5mm of arx] (lpf) {Low-pass\\filter};
% local oscillators
\node[blk, below=6mm of mtx] (lotx) {LO, $f_{\mathrm{t}}$};
\node[blk, below=6mm of mrx] (lorx) {LO, $f_{\mathrm{r}}$};

% signal path
\draw[->] (bb) -- node[below, font=\scriptsize] {$x(t)$} (atx);
\draw[->] (atx) -- node[below, font=\scriptsize] {$x_{\mathrm{dc}}(t)$} (mtx);
\draw[->] (mtx) -- (pa);
\draw[->] (pa) -- (ch);
\draw[->] (ch) -- (mrx);
\draw[->] (mrx) -- (arx);
\draw[->] (arx) -- (lpf);
\draw[->] (lpf.east) -- node[above, font=\scriptsize] {$r(t)$} ++(6mm,0);
\draw[->] (lotx) -- (mtx);
\draw[->] (lorx) -- (mrx);

% the two DC offsets: constants that enter the adders
\node[par, above=4mm of atx] (ctx) {DC offset $c$};
\node[par, above=4mm of arx] (crx) {DC offset $c_{\mathrm{r}}$};
\draw[->] (ctx) -- (atx);
\draw[->] (crx) -- (arx);

\draw[<->, dashed] (lotx) -- node[par, below] {CFO: $\Delta f=f_{\mathrm{t}}-f_{\mathrm{r}}$} (lorx);
\end{tikzpicture}}
 \caption{
 Transmitter and receiver radio chains, showing the origin of the DC offsets and the \ac{CFO}.
 }
 \label{fig:link}
\end{figure}

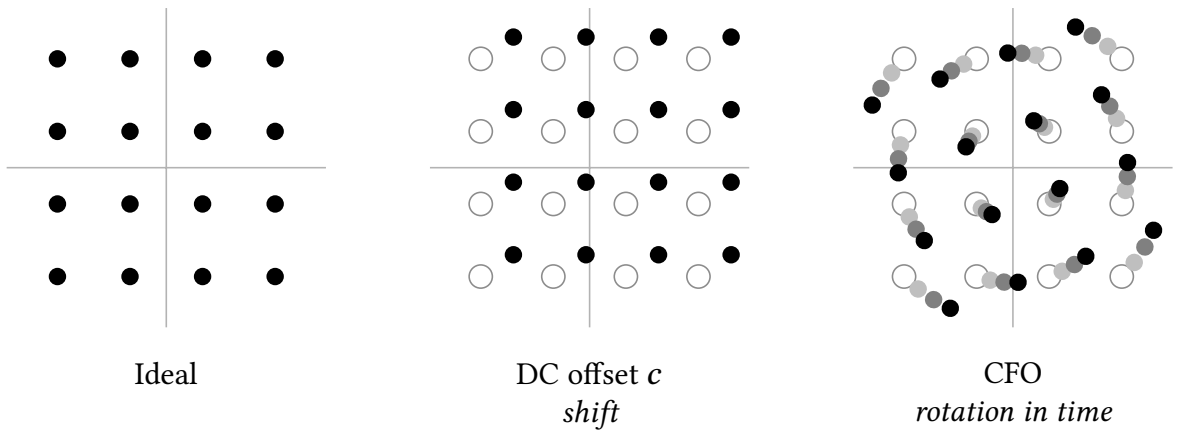
\begin{figure}[t]
 \centering
 % Effect of the DC offset and of the CFO on a 16-QAM constellation (exaggerated).
% Dots: received points; circles: ideal points. Fits a column (about 7.7 cm wide).
% Requires tikz (loaded in main.tex).
\begin{tikzpicture}[font=\footnotesize,
  lbl/.style={font=\scriptsize, align=center}]

\def\qamref{\foreach \ci in {-3,-1,1,3} \foreach \cq in {-3,-1,1,3}
  \draw[black!45, line width=0.3pt] (\ci,\cq) circle[radius=0.32];}
\def\qamaxes{\draw[black!30, line width=0.3pt] (-4.4,0) -- (4.4,0) (0,-4.4) -- (0,4.4);}

\begin{scope}[shift={(0cm,0cm)}, x=2.4mm, y=2.4mm]
  \qamaxes
  \foreach \ci in {-3,-1,1,3} \foreach \cq in {-3,-1,1,3}
    \fill (\ci,\cq) circle[radius=0.24];
  \node[lbl, anchor=north] at (0,-4.9) {Ideal};
\end{scope}

\begin{scope}[shift={(2.8cm,0cm)}, x=2.4mm, y=2.4mm]
  \qamaxes \qamref
  \foreach \ci in {-3,-1,1,3} \foreach \cq in {-3,-1,1,3}
    \fill ({\ci+0.9},{\cq+0.6}) circle[radius=0.24];
  \node[lbl, anchor=north] at (0,-4.9) {DC offset $c$\\{\itshape shift}};
\end{scope}

\begin{scope}[shift={(5.6cm,0cm)}, x=2.4mm, y=2.4mm]
  \qamaxes \qamref
  \foreach \rot/\col in {7/black!25, 14/black!50, 21/black} {
    \begin{scope}[rotate=\rot]
      \foreach \ci in {-3,-1,1,3} \foreach \cq in {-3,-1,1,3}
        \fill[color=\col] (\ci,\cq) circle[radius=0.24];
    \end{scope}
  }
  \node[lbl, anchor=north] at (0,-4.9) {CFO\\{\itshape rotation in time}};
\end{scope}
\end{tikzpicture}
 \caption{
 Effect of the DC offset and of the CFO on a 16-QAM constellation. Dots: received symbols; circles: ideal constellation points. Impairments are magnified for clarity.
 }
 \label{fig:constellation}
\end{figure}

Radio transmitters shape their complex IQ symbols into the baseband signal $x(t)=x_I(t)+j\,x_Q(t)$, which is shifted to the carrier frequency $f_c$ by a mixer driven by a \ac{LO}. The receiver performs the inverse operations using its own LO. Under ideal hardware conditions and a flat channel, the received signal is $r(t)=hx(t)+\eta(t)$, where the complex coefficient $h$ accounts for channel attenuation and phase shift, and $\eta(t)$ represents noise. In this model, signals from different transmitters are indistinguishable.
Figures~\ref{fig:link} and~\ref{fig:constellation} illustrate how the DC offset modifies the radio chain and the received constellation, respectively.

{\bf Origin of the DC Offset.} In a real transmitter, the signal $x_{\mathrm{dc}}(t)$ that drives the mixer can be modelled as per Eq.~\ref{eq:dc}:
\begin{equation}
x_{\mathrm{dc}}(t)=x(t)+c,
\label{eq:dc}
\end{equation}
where the complex number $c$ is the DC offset. The DC offset originates from the offsets of the baseband circuits, including the \acp{DAC}, and from the finite isolation of the mixer, which allows part of the LO signal to leak into the output even when no signal is applied. At the \ac{RF}, $c$ appears as an unmodulated sinusoid at the frequency of the \ac{LO}, with the amplitude and the phase of $c$: this is why the same impairment is referred to as DC offset at the baseband, as \ac{LO} leakage or {\em carrier leakage} at the \ac{RF}, and as I/Q origin offset when visualized on the constellation.

We can identify two relevant properties of the DC offset. First, it is independent of the transmitted signal and not scaled together with $x(t)$. Therefore, its relative contribution depends on the signal amplitude. Second, it originates from hardware imperfections that differ across transmitters, including devices of the same model.

{\bf Effect on Received Symbols.} The receiver introduces its own DC offset, $c_{\mathrm{r}}$, which is added to the incoming signal after its mixer (Fig.~\ref{fig:link}). However, the two offsets are affected differently by the \ac{CFO} $(\Delta f=f_{\mathrm{t}}-f_{\mathrm{r}})$, which originates from the frequency difference between the LOs of the transmitter and receiver. The \ac{CFO} causes a progressive rotation of the received constellation (Fig.~\ref{fig:constellation}), which the receiver estimates and compensates. After CFO correction, the received signal can be expressed as per Eq.~\ref{eq:corr}:
\begin{equation}
r(t)\,e^{-j2\pi\Delta f\,t}=h\,x(t)+h\,c+c_{\mathrm{r}}\,e^{-j2\pi\Delta f\,t}+\tilde{\eta}(t),
\label{eq:corr}
\end{equation}
where $\tilde{\eta}(t)$ has the same statistics as $\eta(t)$. The transmitter DC offset remains constant, while the receiver DC offset rotates at frequency $-\Delta f$. Consequently, averaging over an interval much longer than $1/|\Delta f|$ removes the contribution of the receiver offset. However, for shorter observations, such as a single frame, this contribution may remain significant, particularly when the CFO is small. For example, in our measurements, it is negligible over the coaxial cable but affects the over-the-air recordings (see Sect.~\ref{sec:radio}).

The receiver then recovers the symbols through matched filtering and equalization. These operations are linear: the equalizer removes the gain $h$ of the link from both $h\,x(t)$ and $h\,c$, and the received symbols can be modelled as in Eq.~\ref{eq:shift}:
\begin{equation}
y[n]=s[n]+L+w[n],
\label{eq:shift}
\end{equation}
where $s[n]$ is the transmitted constellation point, $L$ is a complex constant, and $w[n]$ includes the noise and the residual contribution of the receiver offset. Thus, on the constellation, the DC offset shifts all the constellation points by $L$ (Fig.~\ref{fig:constellation}). $L$ has the phase of $c$, and its magnitude is $|c|$ divided by the amplitude of $x(t)$, up to a constant that depends on the filters of the receiver.
Over a flat channel, this shift is independent of channel attenuation and phase, and remains present unless explicitly removed.

\begin{figure}[t]
 \centering
 \includegraphics[width=.8\columnwidth]{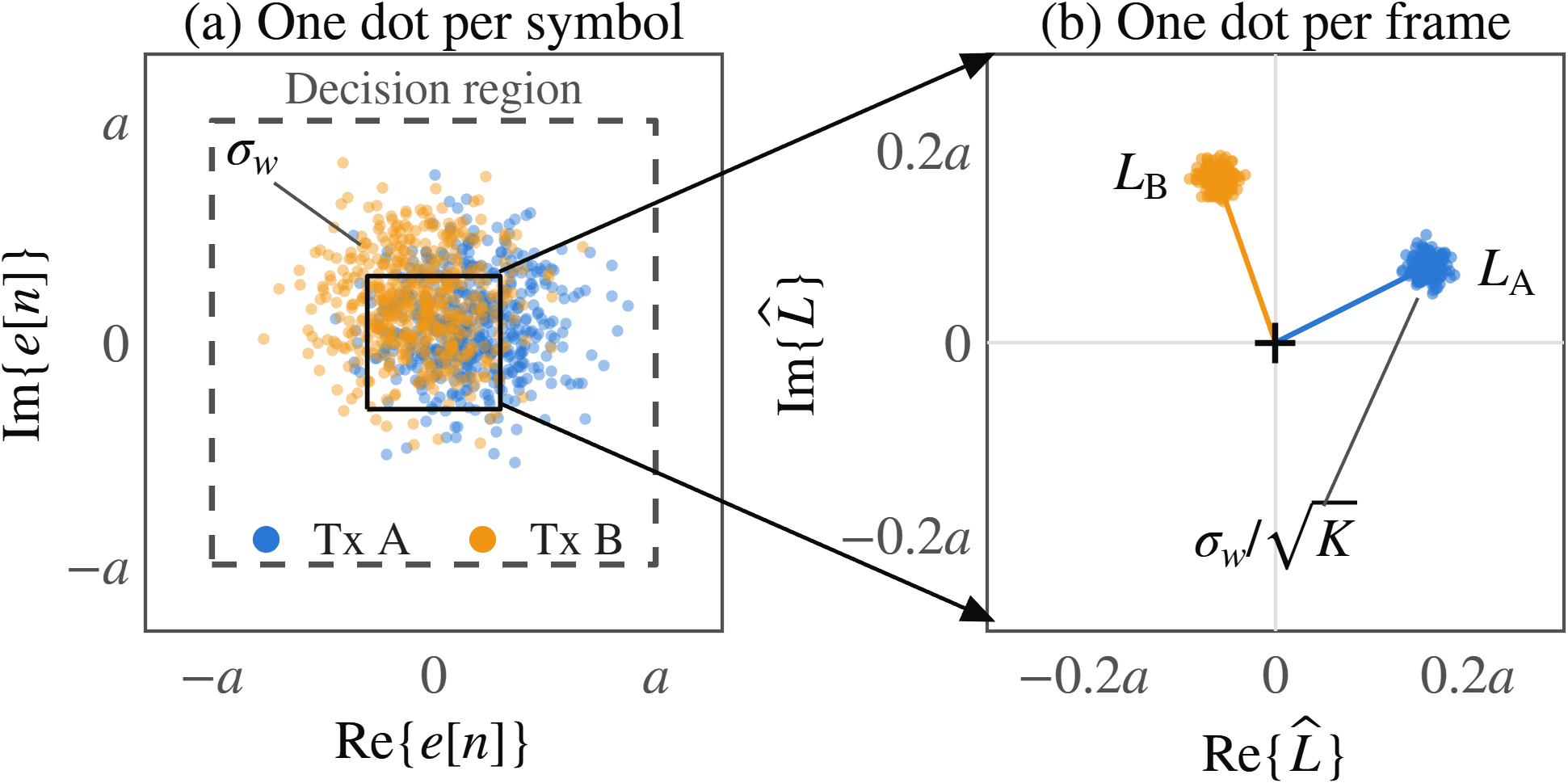}
 \caption{DC Offset Estimation in an example with two transmitters. (a) Error vectors of individual symbols; (b) DC offset estimates obtained by averaging $K=500$ symbols per frame.
 }
 \label{fig:estimate}
\end{figure}

{\bf Relevance for RFFI.} The DC offset can be too small to significantly affect communication performance while remaining measurable for transmitter identification. Let $a$ denote the distance between a constellation point and its decision boundaries, corresponding to half the distance between adjacent constellation points. When $|L|\ll a$, the \ac{SER} remains approximately unchanged. However, RFFI relies on features much smaller than distortions affecting symbol decisions. To illustrate this distinction, we consider the error vector of a received symbol, $e[n]=y[n]-s[n]=L+w[n]$. While noise can conceal the DC offset in an individual symbol (Fig.~\ref{fig:estimate}(a)), its contribution can be reduced by averaging the error vectors over $K$ symbols, as per Eq.~\ref{eq:lhat}:
\begin{equation}
\hat{L}=\frac{1}{K}\sum_{n=1}^{K}\bigl(y[n]-s[n]\bigr)=L+\frac{1}{K}\sum_{n=1}^{K}w[n].
\label{eq:lhat}
\end{equation}
Assuming zero-mean independent noise with standard deviation $\sigma_w$, the estimation error has a standard deviation of $\sigma_w/\sqrt{K}$ per component.  Therefore, increasing $K$ allows us to estimate a shift much smaller than the distance $a$ relevant for symbol decisions. Figure~\ref{fig:estimate} illustrates this effect using a synthetic example with two transmitters and $K=500$ symbols per frame. While the error vectors of individual symbols largely overlap (Fig.~\ref{fig:estimate}(a)), their averages form two distinct distributions (Fig.~\ref{fig:estimate}(b)). Indeed, averaging reduces the standard deviation of the noise by a factor of approx. \mbox{$\sqrt{500}\approx22$}, allowing us to distinguish the transmitters despite their small DC offsets.
Overall, the DC offset introduces a transmitter-dependent component that can be estimated from received symbols, independently of the transmitted data and, with a flat channel, of channel attenuation and phase. Consequently, it can contribute to RFFI unless explicitly removed by the receiver.

\section{Data Collection}
\label{sec:collection}

We conduct a measurement campaign using twelve USRP B200mini-i \acp{SDR} as transmitters and one USRP X410 as receiver, with the parameters reported in Table~\ref{tab:setup}. All transmitters use the same hardware model, software, and configuration, so differences among their signals originate from manufacturing tolerances of their front-ends. We connect each transmitter individually to the receiver through a coaxial cable and a $20$~dB attenuator, obtaining a flat and time-invariant channel. The receiver stores the raw IQ samples, which we demodulate offline.

\begin{table}[t]
\caption{Parameters of the measurement campaign.}
\label{tab:setup}
\centering
\footnotesize
\begin{tabular}{@{}ll@{}}
\toprule
Transmitters & $12\times$ USRP B200mini-i \\
Receiver & USRP X410 \\
Link & Coaxial cable, 20~dB attenuator \\
Carrier frequency & 900~MHz \\
Sample rate & 2~MS/s \\
Symbol rate & 250~kBd (8 samples per symbol) \\
Pulse shaping & RRC, roll-off 0.5, span 10 symbols \\
Frame (2.8~ms) & 200 QPSK $+$ 500 $M$-QAM symbols \\
Modulation order $M$ & 4, 16, 32, 64, 128, 256 \\
Digital peak level & 0.7 of the full scale \\
Tx / Rx gain setting & 60~dB / 35~dB \\
Recordings & 72, of 100~s each \\
Frames per recording & $3.57\times10^{4}$ \\
\bottomrule
\end{tabular}
\end{table}

{\bf Transmitted signal.} Each transmitter continuously sends frames of $2.8$~ms, consisting of a preamble of $200$ known QPSK symbols followed by $500$ $M$-QAM payload symbols, with $M$ ranging from $4$ to $256$. The payload uses Gray mapping and unit average power. Its first five symbols encode the frame sequence number, which seeds the generator of the remaining $495$ pseudo-random symbols. Once the receiver decodes the sequence number, it can reconstruct the transmitted payload. We apply a Root Raised Cosine (RRC) filter with eight samples per symbol to obtain the waveform $x_0(t)$, which we scale before the \ac{DAC} according to Eq.~\ref{eq:scale}:
\begin{equation}
x(t)=s_M\,x_0(t),\qquad s_M=\frac{0.7}{\max_t|x_0(t)|}.
\label{eq:scale}
\end{equation}
The scaling limits the peak amplitude to $0.7$ of the DAC full scale for every modulation order, without affecting the DC offset. We choose $0.7$ to leave a margin below the full scale, so that no sample is clipped by the DAC. The factor $s_M$ ranges from $1.356$ for 4-QAM to $0.849$ for 256-QAM, as higher modulation orders produce larger signal peaks.

{\bf Measurements.} We record each transmitter with all six modulation orders, without changing the setup, obtaining $12\times6=72$ recordings of $100$~s, corresponding to approx. $3.57\times10^4$ frames each. We refer to these recordings collectively as the measurement campaign, and to individual recordings according to their modulation order, e.g., the 16-QAM recording of a transmitter.

{\bf Demodulation.} We process each received frame independently through the following operations: (i) we detect the frame through cross-correlation with the preamble, estimate the \ac{CFO}, and compensate it; (ii) we apply the matched RRC filter and extract one sample per symbol; (iii) we compensate the channel gain, carrier phase, and residual timing error using a seven-tap symbol-spaced linear equalizer, initially trained on the preamble and subsequently driven by its decisions; (iv) we demap the symbols, decode the sequence number, and reconstruct the transmitted payload, discarding frames with more than $10\%$ symbol errors; and (v) we normalize the symbols of each recording to unit average power. We do not remove the constellation shift $L$ (Eq.~\ref{eq:shift}), except where explicitly stated.

\begin{figure}[t]
 \centering
 \includegraphics[width=0.5\columnwidth]{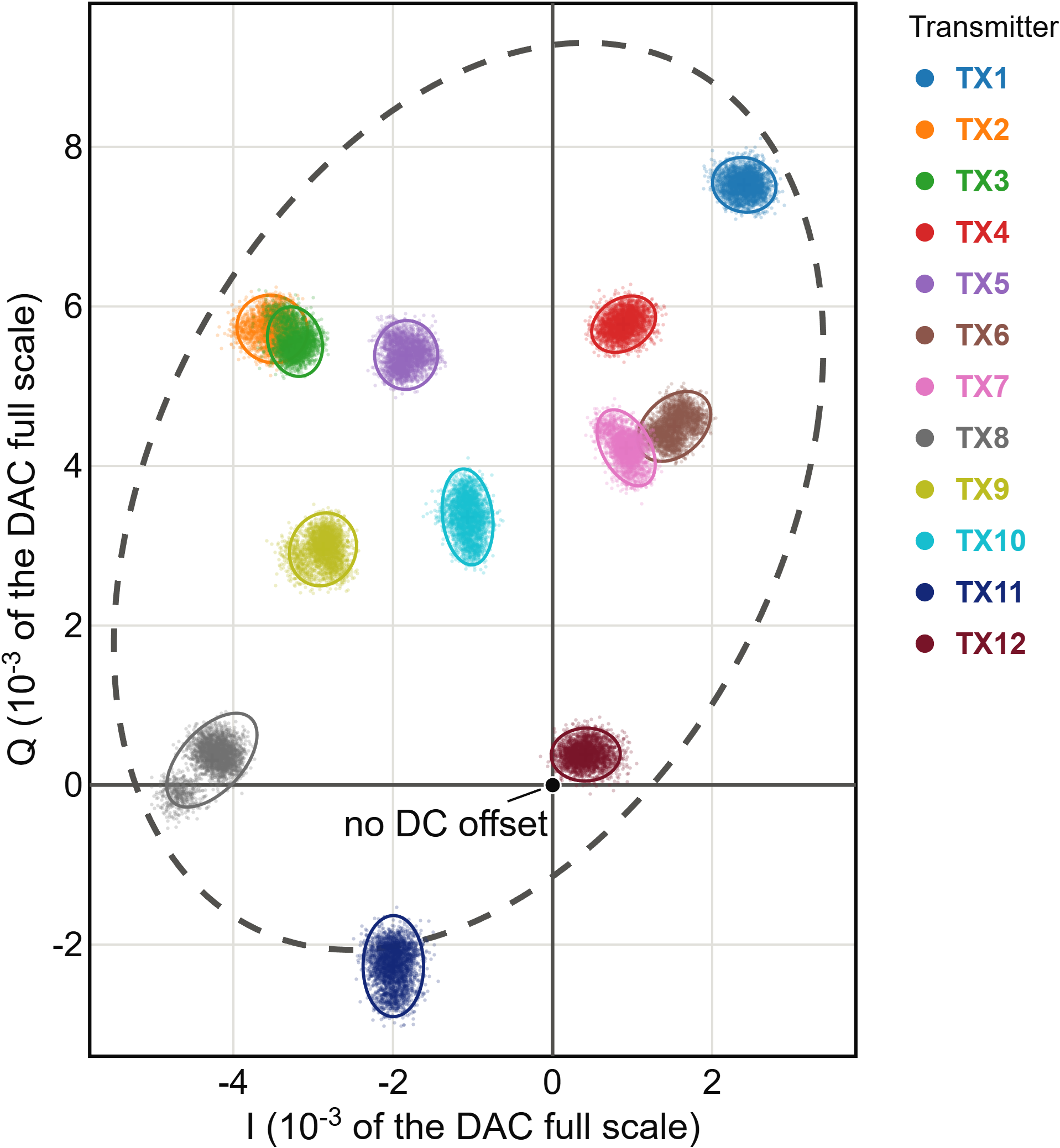}
 \caption{Distribution of the DC offsets of our twelve transmitters. Dots: frame-level estimates; solid ellipses: $95\%$ of the frames; dashed ellipse: estimated transmitter population.
 }
 \label{fig:dcall}
\end{figure}

{\bf DC Offset Estimation.} We estimate the shift $L$~(Eq.~\ref{eq:shift}) by averaging the error vectors of the $K=495$ pseudo-random payload symbols of each frame, according to Eq.~\ref{eq:lhat}. 
We denote the resulting estimate for frame $f$ as $\hat{L}_f$. Since the receiver normalizes the symbols to unit average power, while the \ac{RMS} amplitude of the payload at the DAC is $s_M/\sqrt{8}$~(Eq.~\ref{eq:scale}), Eq.~\ref{eq:lm} holds:
\begin{equation}
L=\frac{c}{s_M/\sqrt{8}}=\sqrt{8}\,\frac{c}{s_M}.
\label{eq:lm}
\end{equation}
We therefore recover the DC offset in units of the DAC full scale by removing the modulation-dependent scaling (Eq.~\ref{eq:id:u}):
\begin{equation}
\hat{c}_f=\hat{L}_f\,\frac{s_M}{\sqrt{8}}.
\label{eq:id:u}
\end{equation}
We refer to $\hat{c}_f$ as the DC offset estimated from the frame $f$.

{\bf The DC offset in our dataset.} In the remainder of the paper, we refer to the twelve transmitters as TX1--TX12, as listed in Table~\ref{tab:dcmean} together with their serial numbers. Figure~\ref{fig:dcall} shows the distribution of the DC offset estimated from the frames of our transmitters, considering all modulation orders. Each dot represents the estimate from a single frame of $2.8$~ms. Without DC offset, the estimates would be distributed around the origin. Instead, the transmitters occupy distinct regions of the complex plane, with only TX12 exhibiting a DC offset close to zero. Table~\ref{tab:dcmean} reports the DC offset of each transmitter in our dataset.
Eleven transmitters exhibit magnitudes between 0.30\% and 0.79\% of the full DAC scale, corresponding to $-50.4$ to $-42.0$~dBFS. The remaining transmitter, TX12, exhibits a considerably smaller offset of $0.06\%$ ($-65.0$~dBFS). According to Eq.~\ref{eq:lm}, the corresponding constellation shift $L$ is between $6.4$~dB (4-QAM) and $10.5$~dB (256-QAM) above these levels. The values of Table~\ref{tab:dcmean} are the centers of the clouds of Fig.~\ref{fig:dcall}. Eight transmitters exhibit clearly separated distributions, while the remaining four form two pairs with overlapping or closely spaced DC offsets: TX2 and TX3, and TX6 and TX7. These observations suggest that the DC offset may provide sufficient information to distinguish individual transmitters, although its discriminative capability depends on the separation between their distributions.

\begin{table}[t]
\caption{
Average DC offset of the twelve transmitters across all modulation orders. Real and imaginary components are expressed in units of $10^{-3}$ of the DAC full scale.
}
\label{tab:dcmean}
\centering
\footnotesize
\begin{tabular}{@{}llrrrr@{}}
\toprule
ID & Serial & Real & Imaginary & Level [dBFS] & Phase [deg] \\
\midrule
TX1 & 32C7D61 & $2.40$ & $7.52$ & $-42.0$ & $72.3$ \\
TX2 & 32CABE2 & $-3.51$ & $5.72$ & $-43.5$ & $121.6$ \\
TX3 & 32C7DE3 & $-3.23$ & $5.56$ & $-43.8$ & $120.1$ \\
TX4 & 32EF562 & $0.89$ & $5.78$ & $-44.7$ & $81.2$ \\
TX5 & 32CAC0B & $-1.83$ & $5.39$ & $-44.9$ & $108.8$ \\
TX6 & 32E3BB1 & $1.53$ & $4.50$ & $-46.5$ & $71.3$ \\
TX7 & 32CABDD & $0.92$ & $4.23$ & $-47.3$ & $77.7$ \\
TX8 & 32EF57F & $-4.27$ & $0.31$ & $-47.4$ & $175.8$ \\
TX9 & 32E3BC0 & $-2.88$ & $2.95$ & $-47.7$ & $134.2$ \\
TX10 & 32C6789 & $-1.06$ & $3.36$ & $-49.1$ & $107.6$ \\
TX11 & 32CABD8 & $-2.00$ & $-2.27$ & $-50.4$ & $-131.3$ \\
TX12 & 32C7D78 & $0.42$ & $0.38$ & $-65.0$ & $42.6$ \\
\bottomrule
\end{tabular}
\end{table}

{\bf DC offset invariance.} For the DC offset to serve as a fingerprinting feature, its value should remain sufficiently stable across transmitted signals and over time. We investigate these properties using the $72$ recordings, with additional results reported in Appendix~\ref{app:stability}. Across the twelve transmitters, the device identity accounts for $99.69\%$ of the variance of the complex DC offset, while the modulation order accounts for only $0.02\%$. Therefore, the average DC offset is largely independent of the modulation order. As for its temporal stability, the only systematic change is the warm-up of the transmitter, which is well known to affect radio fingerprints~\cite{elmaghbub2024blind}. During the first two minutes, the DC offset differs from its settled value by up to $23\%$, while this difference decreases to approximately $2.5\%$ after nine minutes, consistently with the warm-up times reported in~\cite{elmaghbub2024blind}. Excluding this initial variation, the median change of the DC offset over $60$~s is $2.8\%$. These results indicate that the DC offset remains relatively stable within a measurement session after the initial warm-up.

\section{RFFI via the DC Offset}
\label{sec:statid}
In this section, we assess to what extent we can use the DC offset, taken alone, to identify the transmitter, with no other feature of the signal and with nothing else learned but the position and the shape of the clouds of Fig.~\ref{fig:dcall}.  

{\bf Statistical test.} 
We identify transmitters by comparing the DC offset measured on a received frame with the distributions previously observed for each transmitter. To this aim, we divide the available frames into two sets: a training set, used to characterize the DC offset of each transmitter, and a test set, used to evaluate its identification accuracy. As described in Sect.~\ref{sec:collection}, each frame provides an estimate ($\hat{c}_f$) of the DC offset (Eq.~\ref{eq:id:u}), represented by a point in the complex plane. For each transmitter, we model the distribution of these estimates in the training set as a bivariate Gaussian, whose mean and covariance matrix are estimated from the corresponding frames. 
We then classify each frame in the test set by assigning it to the transmitter whose Gaussian distribution yields the highest likelihood, assuming equal prior probabilities. When performing identification on $N$ consecutive frames, corresponding to $N \times 2.8$~ms of signal, we consider independent observations and combine their likelihoods by summing the corresponding log-likelihoods. Note that we chose this elementary statistical test on purpose: if the mean and the covariance matrix are sufficient to identify a transmitter, the high accuracy of more complex classifiers on the same signal may originate from the DC offset alone, and it does not prove that the classifier has learned other features of the hardware (Sect.~\ref{sec:literature}).

\begin{figure}[t]
 \centering
 \includegraphics[width=.8\columnwidth]{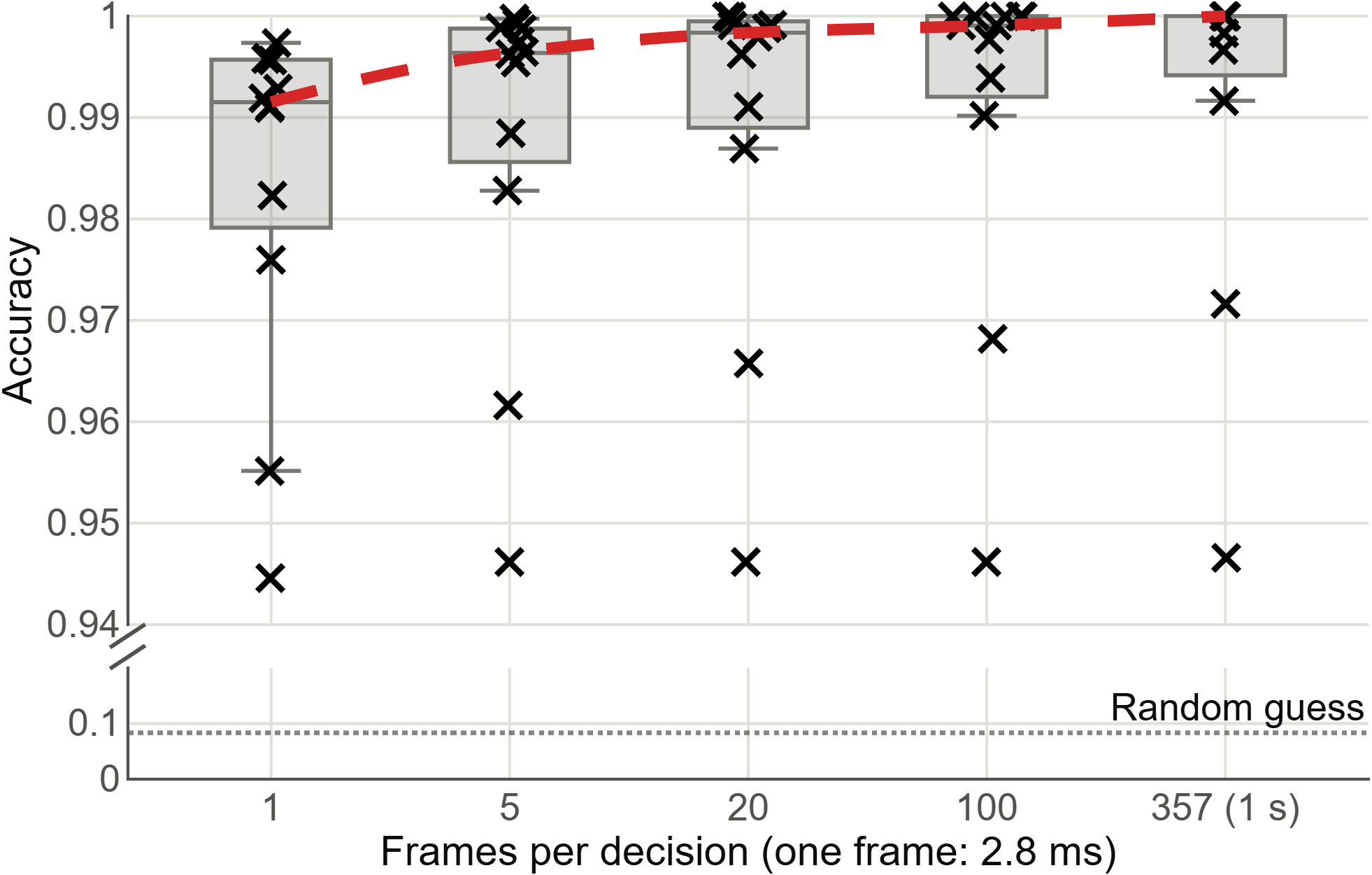}
 \caption{Identification accuracy of our twelve transmitters using only the DC offset, as a function of the number of frames per decision. Crosses: individual evaluation rounds; boxes: quartiles and median; dashed line: median accuracy.
 }
 \label{fig:statid}
\end{figure}

{\bf Transmitter Identification Accuracy.} We evaluate the statistical test on our dataset, considering each modulation order separately. For each transmitter and modulation order, we divide the corresponding recording of $100$~s into two halves of $50$~s, each containing approximately \(1.8 \times 10^4\) frames. We first estimate the Gaussian distributions using the frames of the first half and evaluate the identification accuracy on the second half. We then exchange the two halves, obtaining two evaluation rounds for each of the six modulation orders, for a total of twelve rounds. In each round, we group test frames into blocks of $N$ consecutive frames and compute accuracy as the fraction of correctly identified blocks.

Figure~\ref{fig:statid} reports the identification accuracy across the twelve rounds, considering up to 357 frames, corresponding to observation intervals between $2.8$~ms and approximately $1$~s. With a single frame, the median accuracy is $0.9915$, while the mean is $0.984$. Increasing the observation interval improves the median accuracy to $0.9984$ with 20 frames and $1$ with 357 frames. However, the identification errors are not uniformly distributed among the transmitters. The eight transmitters whose DC offset distributions are clearly separated in Fig.~\ref{fig:dcall} achieve an accuracy above $0.9998$ with a single frame in every round. Conversely, almost all errors involve the two pairs of transmitters whose distributions overlap or are close to each other. In the worst evaluation round, the accuracy increases only from $0.945$ with one frame to $0.947$ with 357 frames. Thus, longer observations provide limited benefits when two transmitters have nearly identical DC offsets.
We also highlight that training and testing are performed on different portions of the same recording.

\begin{finding}
    The DC offset alone can be used to identify a transmitter from a single frame. When its DC offset is apart from the ones of the other transmitters, through a Gaussian test on one frame, i.e., on 2.8~ms of signal, we identify it in our dataset with an accuracy above $0.9998$, and no other feature of the signal is needed. When the DC offsets of two transmitters overlap, a longer observation does not improve identification accuracy.
\end{finding}

{\bf Impact of the Number of Transmitters.} 
As the number of transmitters increases, their DC offsets are more likely to exhibit similar values, potentially reducing identification accuracy. To investigate this aspect, we develop a statistical model that estimates the identification accuracy as a function of the number of transmitters $N_{\mathrm{tx}}$. Specifically, we model the DC offset of each transmitter as a random sample from a population of devices of the same model, whose statistical properties are estimated from our twelve transmitters (see Appendix~\ref{app:population} for more details).

We characterize the model through three sources of variability, expressed as standard deviations along their principal axes, in units of $10^{-3}$ of the full DAC scale. 
The first is the variability of the estimates of the DC offset across frames of the same recording, which we refer to as {\em frame noise} $\sigma=0.12$. This component originates from the residual noise after averaging the error vectors of the $K=495$ symbols of each frame (Eq.~\ref{eq:lhat}). The second is the variability of the average DC offset across recordings of the same transmitter, which we refer to as the {\em drift} (0.13 and 0.17 along the two principal axes). Finally, the third component represents the variability of the average DC offsets across different transmitters, which we refer to as the {\em population spread} (2.0 and 3.0 along the two principal axes).

Based on these measurements, we model the estimates of the DC offset of each transmitter through a Gaussian distribution that accounts for both frame noise and drift. We then assume that the average DC offsets of different transmitters are uniformly distributed within the dashed ellipse of Fig.~\ref{fig:dcall}, which represents the population of devices of the same model. This assumption simplifies the analysis by allowing us to express the probability of confusing two transmitters through the ratio between two areas. Specifically, we define $E_{\mathrm{p}}$ as the area occupied by the population and $E_{\mathrm{t}}$ as the effective area associated with the probability of confusing two transmitters. Their ratio, i.e., $\kappa=E_{\mathrm{p}}/E_{\mathrm{t}}=74.9/0.227=330$, represents the effective number of distinguishable DC offset positions within the population. Consequently, the probability of confusing a frame with that of another given transmitter is approximately $1/\kappa$, leading to an expected identification accuracy of $A(N_{\mathrm{tx}})\approx 1-(N_{\mathrm{tx}}-1)/\kappa$. This relationship indicates that the identification accuracy decreases as additional transmitters are considered. Increasing the observation interval provides limited improvements, since averaging reduces the frame noise proportionally to $1/\sqrt{K}$, but does not eliminate the drift. Considering drift alone, $\kappa$ would increase to 546.

\begin{figure}[t]
 \centering
 \begin{minipage}[t]{0.49\columnwidth}
  \centering
  \includegraphics[width=\linewidth]{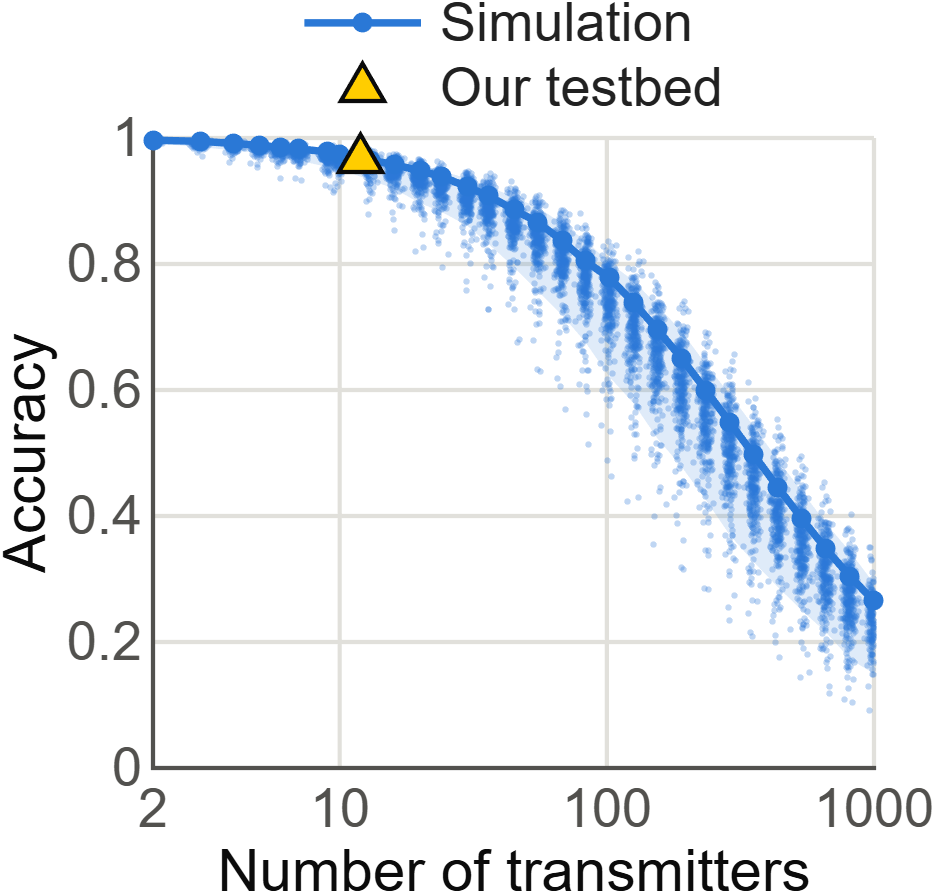}\\[0.5mm]
  \footnotesize (a)
 \end{minipage}\hfill
 \begin{minipage}[t]{0.49\columnwidth}
  \centering
  \includegraphics[width=\linewidth]{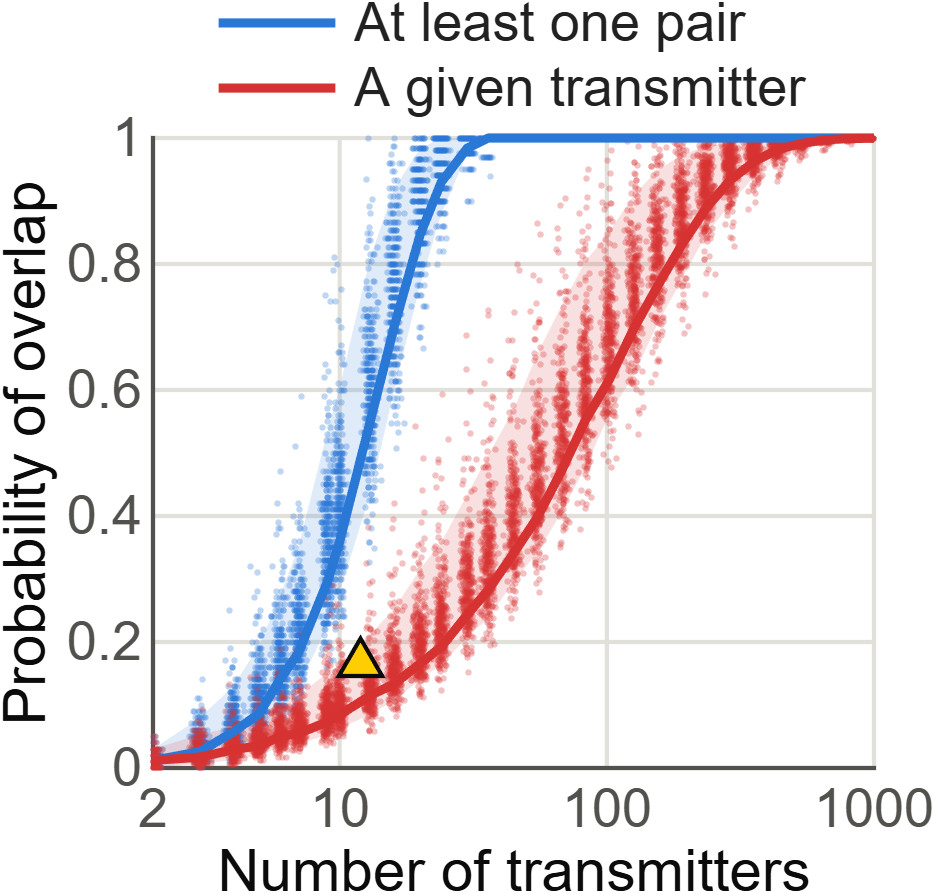}\\[0.5mm]
  \footnotesize (b)
 \end{minipage}
 \caption{Impact of the number of transmitters on DC-offset-based identification. (a) Identification accuracy using a single frame. (b) Probability of overlapping DC offset distributions. Lines: population model; bands: bootstrap uncertainty; triangles: experimental measurements.
 }
 \label{fig:capacity}
\end{figure}

Figure~\ref{fig:capacity} reports the results of a Monte Carlo simulation of the model, considering $N_{\mathrm{tx}}$ between 2 and 1,000. To account for the limited number of devices used to estimate the population parameters, we repeat the analysis on 300 bootstrap samples obtained by resampling the twelve transmitters with replacement. The resulting uncertainty intervals correspond to the 5th and 95th percentiles, with $\kappa$ ranging between 155 and 395. 

Figure~\ref{fig:capacity}(a) shows the identification accuracy obtained from a single frame. For twelve transmitters, the model predicts an accuracy of $0.968$, consistent with the measured accuracy of $0.965$ when training and testing are performed across all six modulation orders. As the number of transmitters increases, the predicted accuracy decreases, remaining above $0.9$ only up to approximately 40 transmitters, with a range between 19 and 48 across the bootstrap samples.
Figure~\ref{fig:capacity}(b) further investigates this limitation by considering the probability that two transmitters exhibit overlapping DC offset distributions. We define two transmitters as overlapping when the statistical test distinguishes them with an accuracy below 0.9, which occurs with a probability of $p_{\mathrm{o}}=0.01$ for two transmitters randomly selected from the population (Appendix~\ref{app:population}). With this model, the probability that at least one pair overlaps reaches 0.5 with only twelve transmitters. Conversely, approximately 70 additional transmitters are required for a given transmitter to overlap with at least one other transmitter with the same probability. These results indicate that the DC offset can effectively distinguish a limited population of transmitters, but its discriminative capability decreases as the number of devices increases.

\begin{finding} 
    The DC offset can be used to distinguish a few tens of transmitters with an accuracy of $0.9$. These figures rely on twelve devices of the same model, on the same receiver and on the drift within a single session.
\end{finding}

\section{Compensating the DC Offset}
\label{sec:compensation}
The previous sections demonstrate that the DC offset $c$~(Eq.~\ref{eq:dc}) is a stable property of the device (Sect.~\ref{sec:collection}), and it is sufficient to identify it (Sect.~\ref{sec:statid}). However, it originates from a constant complex component added to the transmitted baseband signal (Sect.~\ref{sec:background}). Here, we investigate to what extent a transmitter can deliberately modify this impairment through digital signal processing, and whether such manipulation can compromise RFFI techniques relying on it.

{\bf Adversary model.} 
We consider an adversary that aims to manipulate the DC offset of its transmitted signal to interfere with an RFFI system. We consider two objectives: (i) {\em impersonation}, where the adversary modifies its DC offset to be identified as another transmitter, referred to as the target; and (ii) {\em evasion}, where the adversary modifies its DC offset to prevent its identification by an RFFI system, e.g., to avoid device tracking.
We consider an adversary that has full control over the digital baseband samples transmitted by its radio, as in a \ac{SDR}, but does not modify its hardware components. Moreover, the adversary can measure its own DC offset and, in the case of impersonation, that of the target. To this aim, it has access to a receiver capable of capturing and processing the corresponding signals. However, the adversary has no knowledge of the used RFFI classifier, nor access to its classification decisions. Finally, we assume that the adversary does not replay previously recorded signals from the target, but generates its own transmissions while manipulating their DC offset.

{\bf DC Offset Compensation Strategy.}
Since the transmitter controls the digital samples provided to its \ac{DAC}, it can potentially modify the resulting DC offset by introducing an additional constant into these samples. We refer to this operation as {\em DC offset compensation}, or simply {\em compensation}. Specifically, the transmitter adds a complex constant $d$ to every digital sample at the input of the DAC, after the scaling introduced in Eq.~\ref{eq:scale}. The resulting signal can be expressed as in Eq.~\ref{eq:comp}:
\begin{equation}
x'(t)=s_M\,x_0(t)+d.
\label{eq:comp}
\end{equation}
The DAC converts the modified samples, while the analog hardware introduces its own DC offset $c$, as described in Eq.~\ref{eq:dc}. Since both contributions are constant complex components, they combine into a single DC offset, as per Eq.~\ref{eq:cprime}:
\begin{equation}
c'=c+d.
\label{eq:cprime}
\end{equation}
Therefore, by selecting an appropriate value of $d$, the transmitter can modify the magnitude and phase of its DC offset without changing its hardware components or configuration. In the complex plane of Fig.~\ref{fig:dcall}, this operation corresponds to moving the center of the transmitter's DC offset distribution from $c$ to $c+d$.
Since the compensation is added after the scaling factor $s_M$, it does not depend on the modulation order, and the same compensation can be applied across different modulation schemes. 
We experimentally verified this relationship on our hardware (see Appendix~\ref{app:verification}), obtaining a gain of $1.001$ and a phase difference of $-0.2^\circ$ between the applied compensation and the resulting DC offset.

To determine the compensation required to reach a desired DC offset $c^\star$, we follow a three-step procedure. (i)~{\em Measurement}: the transmitter transmits without compensation ($d=0$), while the receiver estimates its DC offset $c$ by averaging the frame-level estimates $\hat{c}_f$ (Eq.~\ref{eq:id:u}) over a recording of $20$ to $30$~s; (ii) {\em Computation}: we determine the required compensation as $d=c^\star-c$, where $c^\star$ can be zero to cancel the DC offset or $c_j$ to match the offset of another transmitter; and (iii) {\em Verification}: we apply $d$ and measure the resulting DC offset $c'$ on a new recording, refining the compensation by adding the residual $c^\star-c'$, if necessary.
In our experiments, the measurements are performed by the receiver of Sect.~\ref{sec:collection}, although any receiver capable of demodulating the signal can be used.

\subsection{Compensation on a Cable Link}
\label{sec:comp_cable}

{\bf Compensation between Two Transmitters.} 
We first evaluate the effectiveness of the compensation by considering two transmitters, namely TX11, which applies the compensation, and TX1, whose DC offset $c_j$ we aim to reproduce, referred to as the target. These transmitters exhibit the largest separation between their DC offsets in Fig.~\ref{fig:dcall}. Specifically, in the measurement session of this experiment, their DC offsets are separated by $11.2\times 10^{-3}$ of the full scale of the DAC, corresponding to approximately $100$ times the standard deviation of the frame-level estimates along the line connecting them ($\sigma=0.11\times 10^{-3}$). According to the procedure described above, the compensation required to reproduce the DC offset of the target is $d=c_j-c=(4.25+j10.34)\times 10^{-3}$, with $|d|=11.2\times 10^{-3}$ ($-39.0$~dBFS).
Rather than applying the entire compensation at once, we progressively modify the DC offset of TX11 by setting $d=\lambda(c_j-c)$, with $\lambda$ ranging from $0$ to $1$. This strategy allows us to evaluate how the identification accuracy changes as the DC offset approaches that of the target. We collect $75$ recordings of $30$~s, corresponding to approximately $10{,}720$ frames each. In this set, $61$ are with compensation, whose measured distance $\delta$ from the target decreases from $8.9\times 10^{-3}$ to $0.02\times 10^{-3}$, and $14$ are without compensation ($d=0$). We consider the recordings using 16-QAM modulation.

\begin{figure}[t]
 \centering
 \includegraphics[width=0.6\columnwidth]{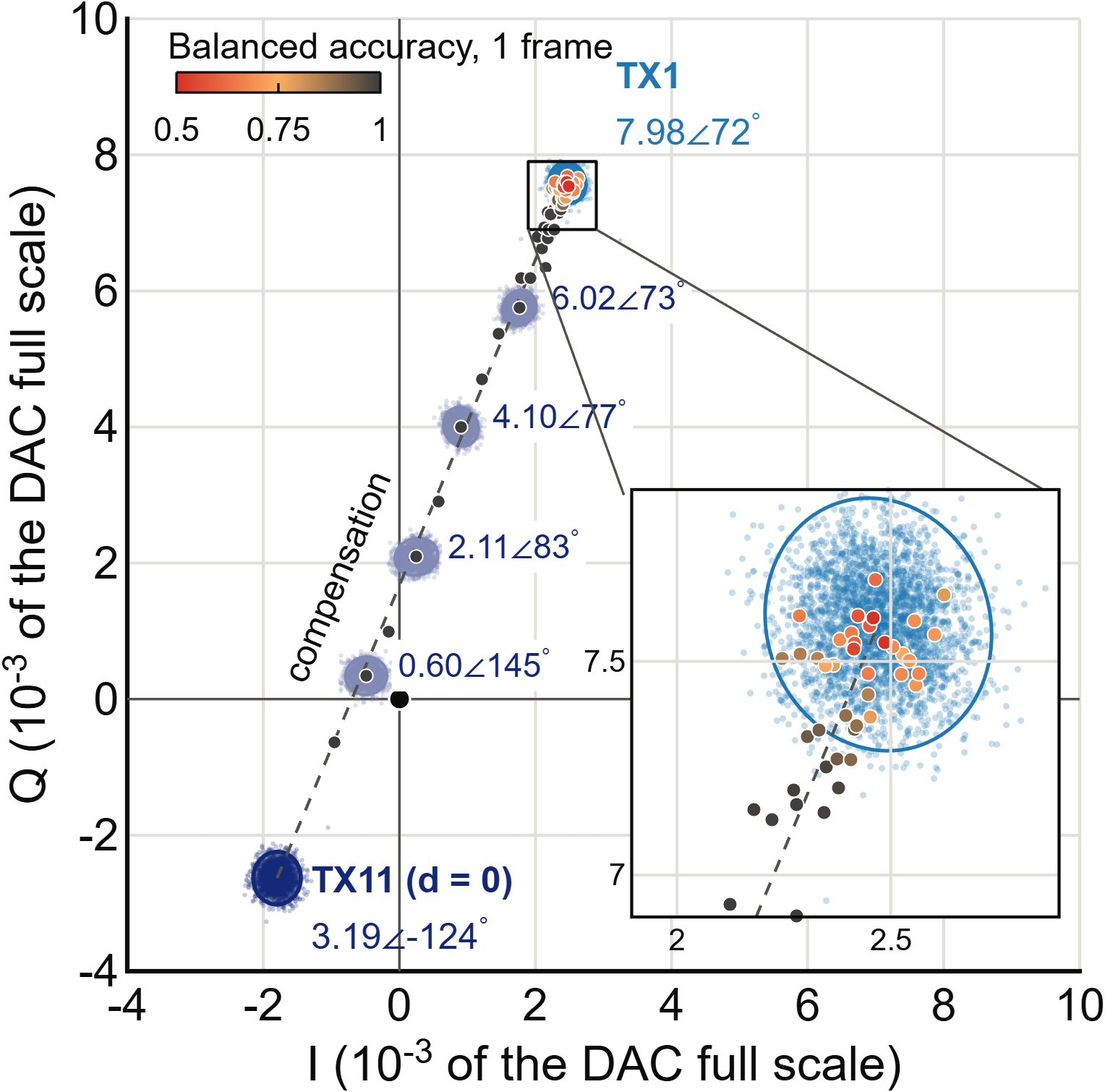}
 \caption{DC offset compensation between two transmitters. 
 Circles: individual recordings, colored according to the balanced accuracy.
 }
 \label{fig:distance:iq}
\end{figure}

Figure~\ref{fig:distance:iq} shows measured DC offsets in the complex plane.
The two dark clouds represent the original distributions of TX11 and TX1, while the lighter clouds correspond to four recordings with compensation. As $\lambda$ increases, the DC offset distribution of TX11 moves toward the target without significant changes in its shape or spread, consistently with Eq.~\ref{eq:cprime}. Along this trajectory, the DC offset also reaches a distance of $0.6\times 10^{-3}$ from the origin, corresponding to a reduction by a factor of five compared with its original magnitude. This confirms that the compensation can both reduce the DC offset and move it toward an arbitrary target value.

We then evaluate the identification accuracy using the statistical test of Sect.~\ref{sec:statid}. We consider two evaluation conditions: (i) the classifier retains the distributions estimated before compensation; and (ii) we estimate the distributions again after compensation, allowing the classifier to learn the modified DC offset. The second condition is the most favorable for the classifier. Specifically, we estimate the distribution of the target from the first $70\%$ of its 16-QAM recording in the original campaign, and that of TX11 from the first $70\%$ of each recording with compensation. We then evaluate the classifier on the remaining $30\%$ of both recordings, considering one decision per frame. We measure identification performance through the balanced accuracy, defined as the average of the fractions of correctly classified frames for the two transmitters. Its value is $1$ when the transmitters are always distinguished and $0.5$ when, on average, all frames of one transmitter are assigned to the other.

For two Gaussian distributions with the same covariance matrix, separated by a distance $\delta$ and with standard deviation $\sigma$ along the line connecting their means, the expected balanced accuracy is $\Phi(\delta/2\sigma)$~\cite{anderson2003multivariate}, where $\Phi$ denotes the standard Gaussian cumulative distribution function. The measurements follow this prediction across the entire compensation trajectory.
Indeed, the balanced accuracy is at least 0.99 when the distance from the target exceeds approximately $5\sigma$, while it approaches $0.5$ when $\delta$ decreases below $\sigma$.
Overall, three considerations emerge. First, since $\sigma$ corresponds to approx. $1\%$ of the original separation between the two transmitters, the compensation must reproduce the target DC offset with comparable precision to prevent their identification.
Second, the results also show that retraining the classifier substantially affects its resistance to compensation. When we retain the distributions estimated before compensation, the balanced accuracy drops to $0.5$ for all recordings within $3.9\times 10^{-3}$ of the target, corresponding to approx. $35\sigma$. Conversely, when we estimate the distributions again after compensation, the classifier distinguishes the transmitters until their DC offsets approach within approx. $\sigma$.
Finally, increasing the observation interval provides limited improvements. With $100$ frames per decision, the balanced accuracy remains below $0.99$ for distances up to $0.24\times 10^{-3}$, compared with $0.52\times 10^{-3}$ when using a single frame. This limited improvement is due to the drift of the DC offset within a recording, which cannot be removed by averaging consecutive frames.

{\bf Compensation across All Transmitters.} To verify whether the compensation achieves similar results across different devices, we extend the previous experiment to all twelve transmitters of our dataset. Specifically, we repeat the procedure described above with each of the other eleven transmitters, selecting as the target the transmitter whose DC offset is farthest from its own in Fig.~\ref{fig:dcall}. The target is TX11 for eight transmitters and TX1 for the remaining three. Overall, we consider 282 recordings with compensation and 80 without compensation ($d=0$).

\begin{figure}[t]
 \centering
 \includegraphics[width=0.6\columnwidth]{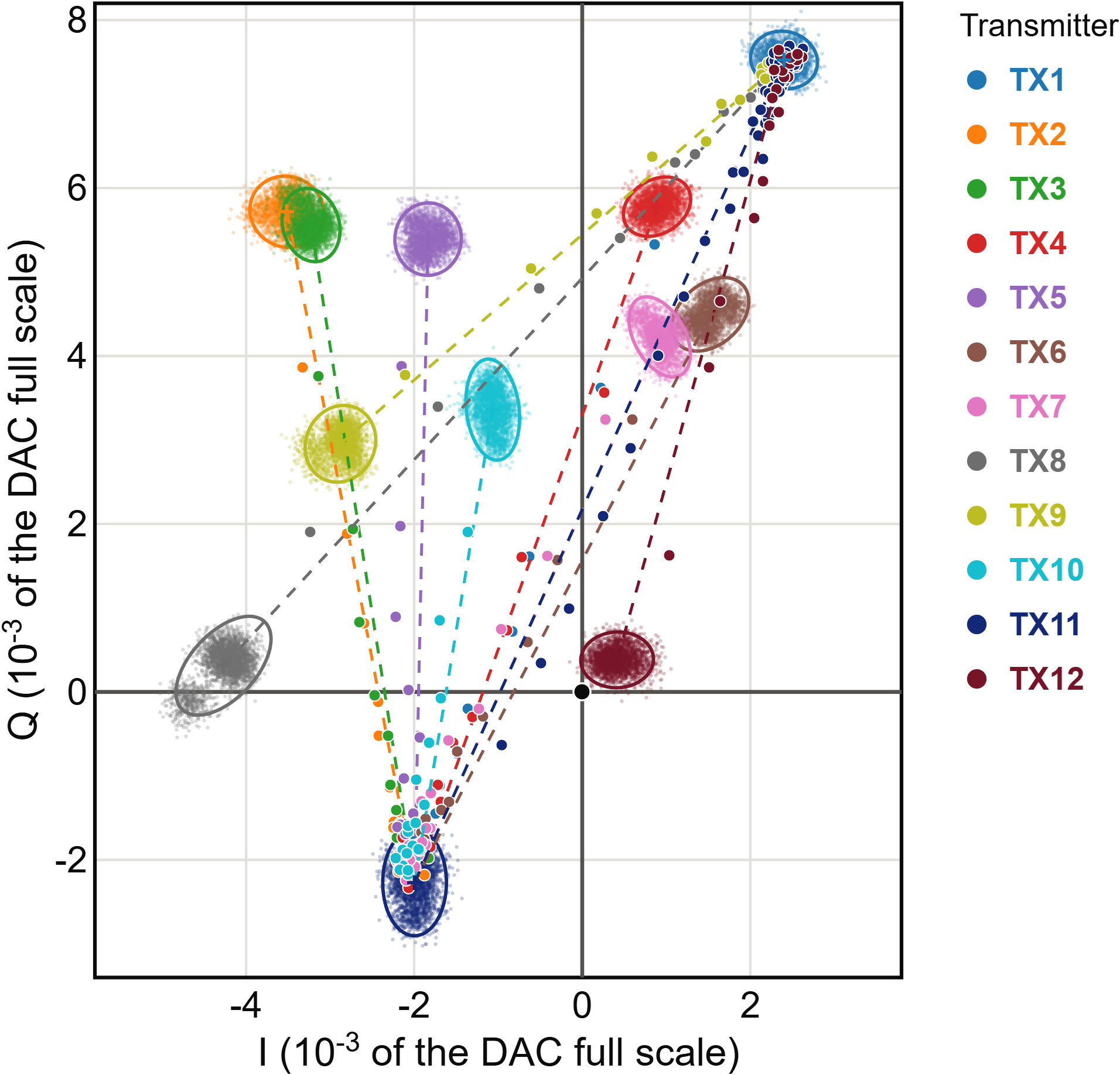}
 \caption{DC offset compensation across the twelve transmitters. Dashed lines: trajectories toward the selected targets; dots: measured DC offsets with compensation.
 }
 \label{fig:pool:iq}
\end{figure}

\begin{figure}[t]
 \centering
 \includegraphics[width=.8\columnwidth]{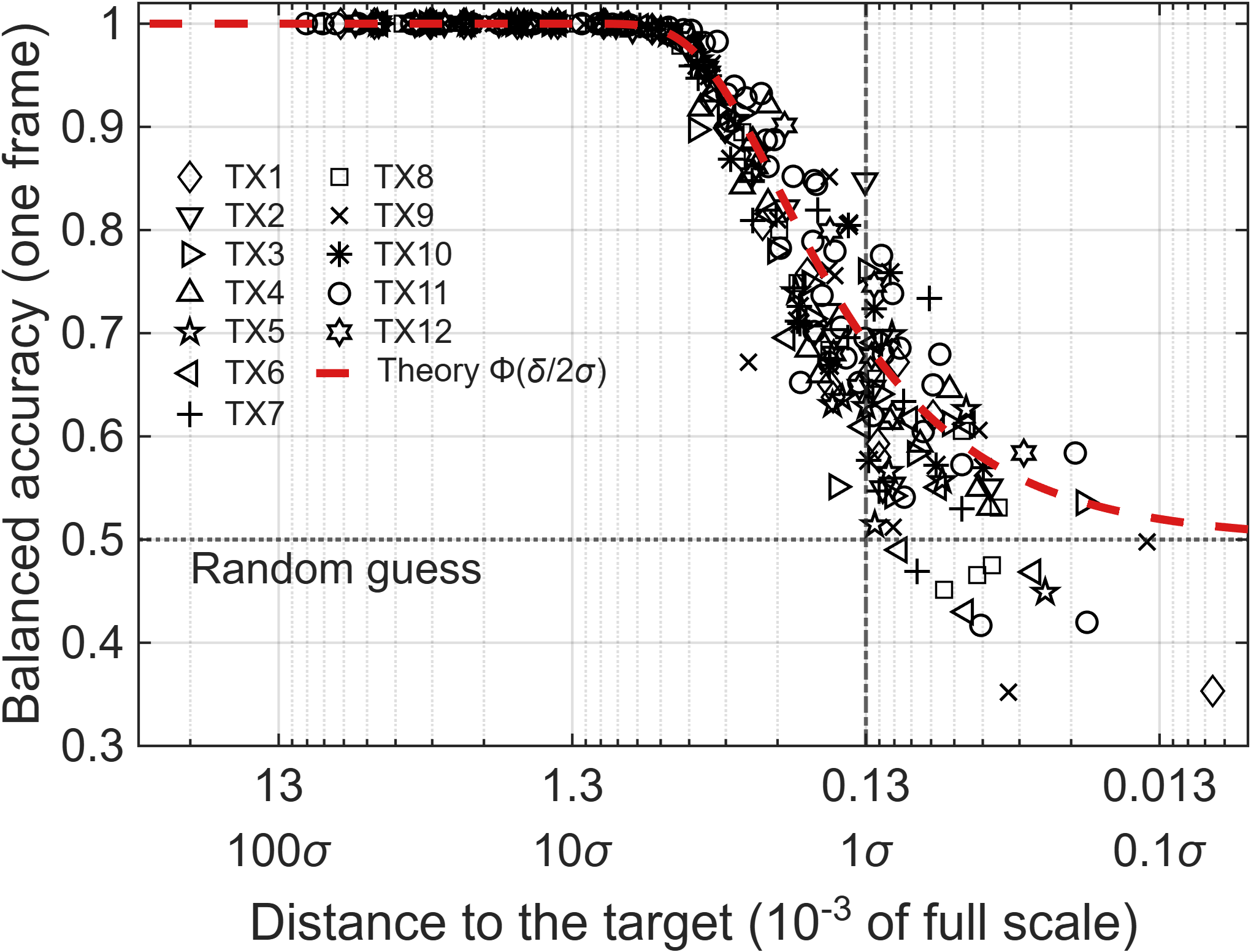}
 \caption{Balanced accuracy of the twelve transmitters against their respective targets, as a function of the distance between their DC offsets. Dashed line: theoretical prediction.
 }
 \label{fig:pool:acc}
\end{figure}

Figure~\ref{fig:pool:iq} shows the trajectories of the DC offsets of the twelve transmitters as we progressively apply the compensation. The initial distances from their respective targets range between $5.2\times 10^{-3}$ and $10.9\times 10^{-3}$ of the full DAC scale, corresponding to between $39\sigma$ and $99\sigma$.
Across all transmitters, $\sigma$ ranges between $0.11\times 10^{-3}$ and $0.13\times 10^{-3}$. We observe that every transmitter can reproduce the DC offset of its target with a residual distance between $0.01\times 10^{-3}$ and $0.06\times 10^{-3}$, corresponding to less than $\sigma/2$.

We then evaluate the identification accuracy using the statistical test of Sect.~\ref{sec:statid}, retraining the classifier on each recording with compensation, as in the previous experiment. Figure~\ref{fig:pool:acc} reports the balanced accuracy with a single frame, as a function of the distance $\delta$ from the target, also expressed in units of $\sigma$ to compare different transmitters.
The measurements follow the theoretical prediction $\Phi(\delta/2\sigma)$ across all transmitters. Specifically, the balanced accuracy remains above $0.99$ for distances exceeding $5\sigma$, while its median decreases to $0.88$ between $2\sigma$ and $3\sigma$, $0.71$ between $\sigma$ and $2\sigma$, and $0.58$ below $\sigma$. In the latter case, the balanced accuracy ranges between $0.35$ and $0.78$ across 73 recordings.
These results confirm that the observations obtained with two transmitters extend to all devices in our dataset. In particular, the compensation can reproduce the target DC offset with sufficient precision to prevent reliable identification, even when the classifier is retrained after compensation. When we retain the distributions estimated before compensation, the balanced accuracy reaches $0.5$ for all recordings within $2\times 10^{-3}$ of the target, i.e., up to a distance of at least $15\sigma$ from it.

{\em Impersonation of Arbitrary Targets.} 
We now investigate whether the compensation can be applied to impersonate any of the other transmitters in our dataset. To this aim, we consider TX11 as the transmitter applying the compensation and each of the other eleven transmitters as a potential target. For each target, we apply the entire compensation ($\lambda=1$) and use a recording of $20$~s, corresponding to approximately $7{,}150$ frames.
We observe that TX11 can reproduce the DC offset of every target with a residual distance between $0.04\times 10^{-3}$ and $0.14\times 10^{-3}$ of the full scale of the DAC, corresponding to approximately $\sigma$. The required compensation ranges between $-48.9$ and $-39.2$~dBFS, i.e., between $0.36\%$ and $1.1\%$ of the full scale. We then evaluate the identification accuracy using the statistical test of Sect.~\ref{sec:statid}, retaining the distributions estimated during the original measurement campaign and considering all twelve transmitters as possible identities. The classifier assigns between $0.942$ and $1$ of the frames to the corresponding target. These results demonstrate that a transmitter can reproduce the DC offset of any other device in our dataset, and be identified as that device by a classifier relying exclusively on this impairment.

{\em Impact on Communication Performance.} We finally investigate to what extent the compensation affects the communication performance. Across all experiments of this section, the magnitude of the compensation never exceeds $11.2\times 10^{-3}$ of the full scale of the DAC ($-39$~dBFS). Consequently, the maximum amplitude of the transmitted samples increases from $0.7$ to at most $0.711$ of the full DAC scale, without exceeding the available dynamic range. Moreover, the compensation remains smaller than the distance between a constellation point and its decision boundaries, which is $115\times 10^{-3}$ of the full scale for 16-QAM and $23\times 10^{-3}$ for 256-QAM, before accounting for noise. The DC offsets of the targets are also limited to $7.9\times 10^{-3}$ of the full scale.
To quantify the impact on communication performance, we compare the \ac{SER} measured with and without compensation. Across the $282$ recordings with compensation, the SER is $2.9\times 10^{-6}$, compared with $5.6\times 10^{-6}$ across the $80$ recordings without compensation. These results indicate that the compensation does not introduce a measurable degradation in communication performance in the considered experiments.

\begin{finding}
    A transmitter can deliberately modify its DC offset to reproduce that of another device, without degrading communication performance. In our experiments, all twelve transmitters successfully reproduce the DC offset of their respective targets, and one transmitter can impersonate any of the other eleven devices against a classifier relying exclusively on this impairment.
\end{finding}

\subsection{Compensation on a Radio Link}
\label{sec:radio}

We now investigate whether DC offset compensation remains effective over a wireless channel, where the received signal is also affected by propagation conditions.

{\bf Experimental Setup.} We repeat the experiments using the same twelve transmitters and receiver described in Sect.~\ref{sec:collection}, replacing the coaxial connection with omnidirectional antennas (Ettus VERT900). We place the devices in line of sight, a few meters apart, in an office environment. We increase the receiver gain from $35$ to $50$~dB, while keeping the other parameters of Table~\ref{tab:setup} unchanged, including the carrier frequency of $900$~MHz and the transmitter gain.

{\bf Compensation Effectiveness.} We consider the same transmitter-target pairs introduced in Sect.~\ref{sec:comp_cable} and, for each transmitter, we apply the entire compensation in a single step ($\lambda=1$).
We first collect approximately $32{,}000$ frames from each of the two target transmitters. We then perform a measurement session for each transmitter using 16-QAM modulation, after a warm-up period of $10$~min. Specifically, we collect three recordings of $30$~s without compensation ($d=0$), which we use to estimate its original DC offset $c$. We then collect one recording with compensation ($d=c_j-c$), followed by another recording without compensation to verify the original conditions. We evaluate the identification accuracy using the statistical test of Sect.~\ref{sec:statid}, trained on the original signals of the transmitter and its target, both collected over the air, and considering one decision per frame.

\begin{figure}[t]
 \centering
 \includegraphics[width=.8\columnwidth]{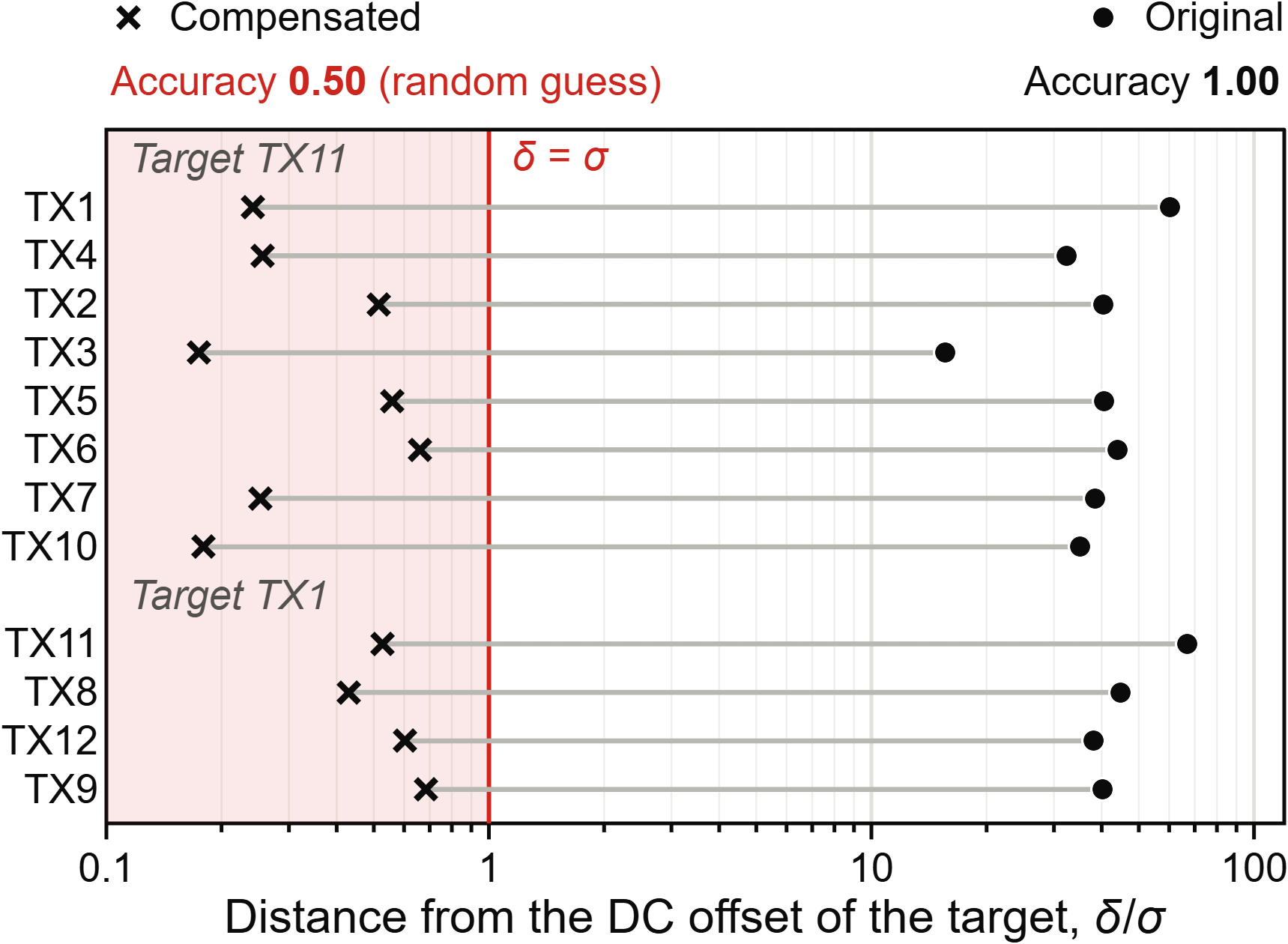}
 \caption{Over-the-air compensation: distance between each transmitter and its target, without (circles) and with (crosses) compensation. The red region indicates distances below the standard deviation $\sigma$ of the frame-level estimates.
 }
 \label{fig:radio}
\end{figure}

Figure~\ref{fig:radio} reports the distance $\delta$ between the DC offset of each transmitter and that of its target, relative to the frame noise $\sigma$. Without compensation, the distances range between $16\sigma$ and $67\sigma$, corresponding to $6.0\times 10^{-3}$ to $10.5\times 10^{-3}$ of the full scale of the DAC. After applying the compensation, the distances decrease to between $0.17\sigma$ and $0.69\sigma$, corresponding to $0.03\times 10^{-3}$ to $0.11\times 10^{-3}$ of the full scale. Therefore, every transmitter reproduces the DC offset of its target within $\sigma$ at the first attempt, consistently with the results obtained over the coaxial cable. Accordingly, the balanced accuracy decreases from $1$ to $0.5$ for all twelve transmitters, with every frame collected under compensation assigned to the corresponding target.

{\bf Impact of the Radio Link.} We further investigate how the wireless channel affects the variability of the DC offset estimates. Compared to the cable experiments, the standard deviation $\sigma$ increases by a median factor of $1.5$ across all transmitter-target pairs, with individual factors ranging between $1.3$ and $4.3$. Consequently, the absolute distance within which two transmitters become difficult to distinguish is larger over the air. However, this increase does not originate from propagation noise. As discussed in Sect.~\ref{sec:background}, the receiver introduces its own DC offset $c_{\mathrm{r}}$, which rotates at frequency $-\Delta f$ after \ac{CFO} correction (Eq.~\ref{eq:corr}). Since a single frame is too short to average out this component, it contributes to the variability of the estimated DC offset. Based on the measured \acp{CFO}, we estimate that fewer than $30$ consecutive frames are sufficient to average out this contribution for all transmitters. After removing the rotating component, the median standard deviation decreases to $0.12\times 10^{-3}$ of the full scale, matching the value observed over the cable. These results indicate that the wireless channel does not significantly affect the DC offset of the transmitter or the variability of its estimates once the receiver's contribution is removed.

\begin{finding}
    DC offset compensation remains effective over the air. All twelve transmitters reproduce the DC offset of their targets within $\sigma$ in a single step, causing a classifier relying on this impairment to assign their frames to the corresponding targets.
\end{finding}

\section{Dependence of Existing RFFI Classifiers on the DC Offset
}
\label{sec:literature}

In this section, we evaluate whether DC offset compensation affects the identification accuracy of existing RFFI classifiers, and to what extent removing this impairment allows them to distinguish transmitters through other signal characteristics.

\begin{figure}[!tp]
 \centering
 \input{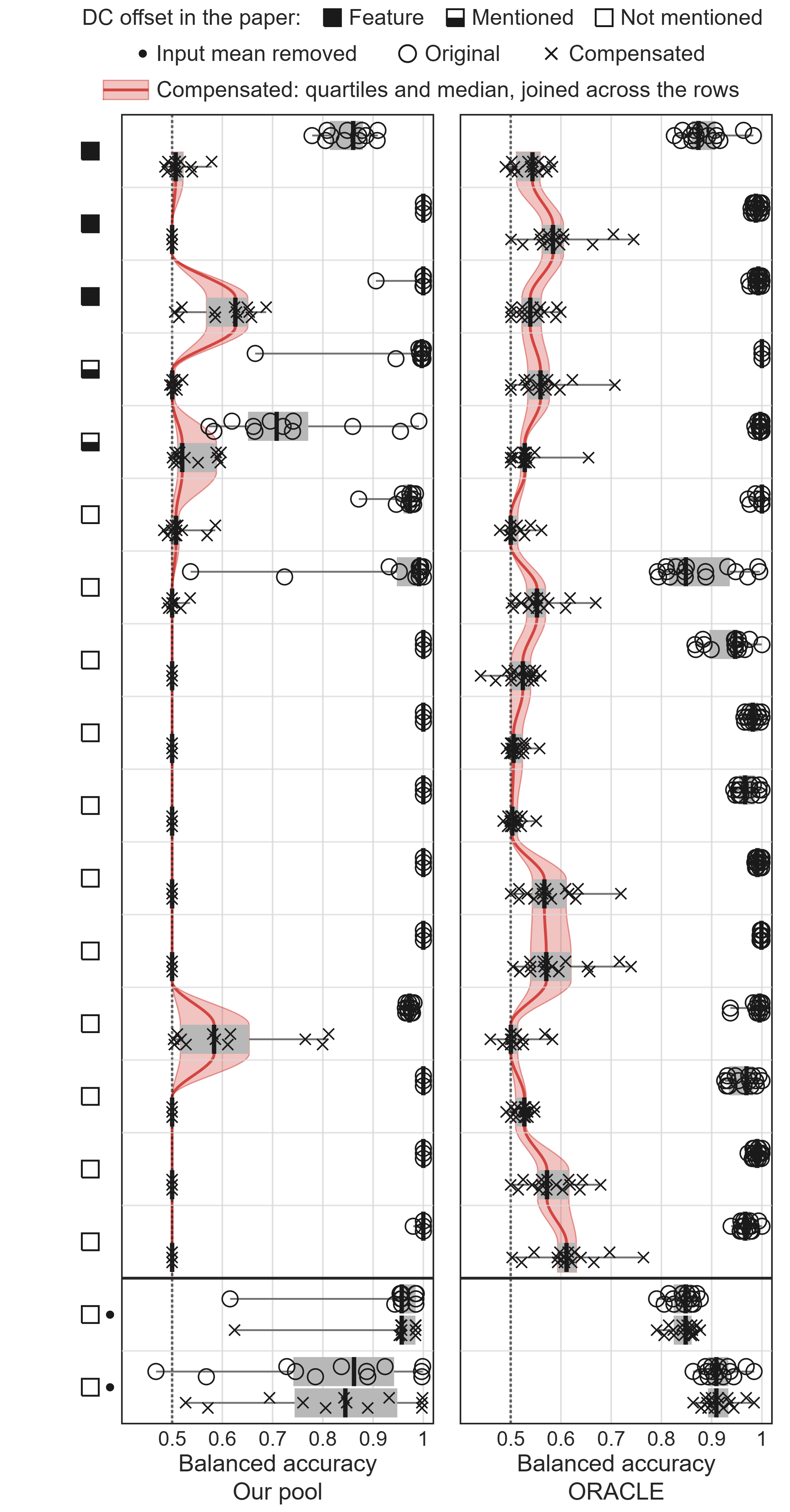}
 \caption{Balanced accuracy of eighteen RFFI classifiers without (circles) and with (crosses) DC offset compensation, evaluated on our radios (left) and on the ORACLE dataset with a common channel (right). Gray bands: quartiles; thick marks: medians.
 }
 \label{fig:lit:summary}
\end{figure}

{\bf Classifiers.} We select and reimplement eighteen RFFI classifiers proposed in the literature between 2008 and 2026, including fourteen \acp{NN} and four techniques based on handcrafted features~\cite{brik2008paradis,peng2019design,zheng2019fid,zhou2021robust}. The selection covers the most cited techniques based on handcrafted features and on \acp{NN}~\cite{brik2008paradis,peng2019design,riyaz2018deep,peng2020deep,jian2020deep}, classifiers published in major security~\cite{shen2022towards,tang2024causal,smailes2025satiq}, networking~\cite{zheng2019fid,zhao2024cross,jing2025investigation}, communication and signal processing~\cite{merchant2018deep}, and Internet of Things venues~\cite{yu2019robust,zhou2021robust}, and the latest proposals, published in 2026~\cite{xiao2026cross,wang2026robust,su2026prototype,albousayri2026replicating}. These classifiers were originally developed for different wireless technologies, e.g., IEEE~802.11, ZigBee, LoRa and Bluetooth, and for the Iridium satellites. We adapt each classifier to our transmitted frames, replacing the original preamble where necessary, while preserving its input representation, architecture, and decision rule. \opensciencesentence We also analyze how the original publications consider the DC offset. Among the eighteen classifiers, three explicitly use or estimate this impairment as a feature, two mention it without directly exploiting it, and thirteen do not mention it (see squares in Fig.~\ref{fig:lit:summary}).
Notably, FID~\cite{zheng2019fid} explicitly discards the I/Q origin offset among the features inherited from PARADIS~\cite{brik2008paradis}, considering it dependent on the transmitted data. However, as demonstrated in Appendix~\ref{app:stability}, the DC offset does not depend on the transmitted data.

{\bf Evaluation.} We evaluate the classifiers on the twelve transmitter-target pairs introduced in Sect.~\ref{sec:compensation}, considering two conditions: (i) without compensation, using the recordings collected with $d=0$; and (ii) with compensation, using the $73$ recordings in which the DC offset of the transmitter is within $\sigma$ of its target. For each pair, we represent the target through its original 16-QAM recording and train the classifiers on signals without compensation. The only exception is PARADIS~\cite{brik2008paradis}, which we train again on the compensated signals, providing the most favorable condition for identification.

Figure~\ref{fig:lit:summary} (left) reports the balanced accuracy of the eighteen classifiers in both conditions. Without compensation, fifteen classifiers achieve an average balanced accuracy of at least $0.92$ across the twelve transmitter-target pairs, while the remaining three achieve values between $0.73$ and $0.85$. However, when we apply the compensation, sixteen classifiers can no longer reliably distinguish the transmitters from their targets. For nine classifiers, the balanced accuracy decreases to $0.5$ for every pair, with all compensated frames assigned to the target. For the remaining seven, the average balanced accuracy ranges between $0.50$ and $0.61$. These results demonstrate that modifying only the DC offset is sufficient to compromise the identification decisions of most evaluated classifiers, despite their different architectures and input representations.
The two classifiers that are not affected are the ones of Merchant et al.~\cite{merchant2018deep} and Tang et al.~\cite{tang2024causal}, whose balanced accuracy is 0.94 and 0.82 in both conditions. These classifiers subtract the mean of their input, thereby removing the DC offset, although their original papers do not explicitly associate this operation with the DC offset (dots in Fig.~\ref{fig:lit:summary}). To verify its role, we modify their implementations to preserve the mean of the input. In this condition, the balanced accuracy decreases from $1$ to $0.5$ for Merchant et al. and from $1$ to $0.55$ for Tang et al. These results confirm that the removal of the DC offset is responsible for their resistance to compensation.

{\bf Evaluation on a Public Dataset.} To verify that our findings extend to radios of a different model, we repeat the analysis on the public dataset ORACLE~\cite{sankhe2019oracle}. ORACLE includes recordings of sixteen Ettus USRP X310 transmitters, without artificially introduced impairments, communicating with an Ettus USRP B210 receiver over a distance of $2$~ft. Each transmitter sends the same IEEE 802.11a frame, with two recordings available per device. As in our dataset, the DC offset alone provides highly discriminative information, achieving an identification accuracy of $0.998$ from a single frame. However, each recording in ORACLE is affected by a different propagation channel, which can itself reveal the identity of the transmitter. To isolate the contribution of the hardware impairments, we replace the channel of each frame in software with the average channel estimated across all recordings, while preserving the DC offset and I/Q imbalance. We train the classifiers on the first recording of each transmitter and evaluate them on the second. We also apply the compensation in software, reproducing the effect experimentally verified on our radios.
Figure~\ref{fig:lit:summary} (right) reports the results. Without compensation, the sixteen classifiers that retain the DC offset achieve an average balanced accuracy of at least $0.88$. After compensation, their average balanced accuracy decreases to values between $0.51$ and $0.61$, consistently with the results obtained on our radios. Conversely, Merchant et al.~\cite{merchant2018deep} and Tang et al.~\cite{tang2024causal} remain unaffected, as they remove the mean of their input. When we retain the original propagation channels, the balanced accuracy after compensation ranges between $0.50$ and $0.87$, indicating that some classifiers also exploit channel-dependent characteristics.

{\bf Impact of DC Offset Removal.} Finally, we investigate how removing the DC offset affects the identification accuracy of the evaluated classifiers. To this aim, we estimate and subtract the DC offset from each received frame using its preamble, and retrain the sixteen classifiers that originally retained this impairment. We repeat the evaluation on both datasets, with and without compensation.
After removing the DC offset, the compensation no longer affects the identification decisions. On our radios, the balanced accuracy changes by at most $0.02$ between the two conditions. However, removing the DC offset also reduces the accuracy among the twelve transmitters (random guess: $0.083$): six classifiers retain between $0.78$ and $0.99$, while the remaining ten fall below $0.45$.
We observe a reduction in identification accuracy for all sixteen classifiers on ORACLE, as well.

\begin{finding}
    Most evaluated RFFI classifiers heavily rely on the DC offset, even when they do not explicitly consider it. In our experiments, sixteen of the eighteen classifiers fail to distinguish a transmitter from its target after compensation, including eleven whose original publications never mention the DC offset. Removing this impairment prevents the demonstrated manipulation, but substantially reduces identification accuracy.
\end{finding}

\section{Discussion}
\label{sec:discussion}

In this section, we analyze how the DC offset is treated in the broader RFFI literature, compare our compensation technique with previous impersonation approaches, discuss the limitations of our analysis, and provide recommendations for future RFFI systems.

{\bf Literature Analysis.} We collect and analyze $923$ papers on RFFI, including $212$ published in major security, networking, and communication venues. We conduct the analysis in three steps. (i) We search each paper, excluding its references, for mentions of the DC offset under its different names, including I/Q offset, origin offset, and carrier leakage. (ii) We examine the papers that mention it to determine its role and whether its controllability is considered. For papers that do not mention it, we investigate whether their classifiers consider signal representations that preserve the DC offset. (iii) We identify statements describing radio fingerprints as difficult or impossible to forge, modify, or reproduce.
We perform the analysis using a language model, with two independent readings of each paper and a further examination of conflicting classifications. To assess the reliability of this procedure, we manually inspect $31$ papers, including ten randomly selected from each of three categories and one classifier evaluated in Sect.~\ref{sec:literature}. We confirm all ten classifications concerning the assumed immutability of the DC offset and all ten concerning the difficulty of forging fingerprints. Conversely, only five of the ten classifications concerning the presence of the DC offset in the classifier input are correct. The remaining cases involve datasets whose equalization removes the DC component or classifiers evaluated exclusively on simulated signals without DC offset. We therefore reexamine all papers involving these conditions and correct the corresponding classifications.\opensciencelist{}
Our analysis reveals that $742$ of the $923$ papers ($80\%$) do not mention the DC offset. A similar proportion is observed among papers published in the main venues, where $164$ out of $212$ ($77\%$) do not discuss this impairment. Among these, $148$ propose or evaluate an identification technique. For $96$ of them ($65\%$), the described processing preserves constant components in the classifier input: $58$ do not report normalization, $34$ only scale the signal, and four subtract a mean computed over the entire dataset. None of these operations removes the DC offset independently from each transmitter. Among the remaining papers, $34$ explicitly remove or exclude constant components, while $18$ do not provide sufficient information for classification. Notably, only nine papers subtract the mean of each frame, and none explicitly associates this operation with removing the DC offset.
These results indicate that a substantial fraction of existing RFFI techniques may receive the DC offset as part of their input without explicitly considering its contribution to identification. However, the absence of a documented removal operation does not necessarily imply that the impairment reaches the classifier, as additional processing may be performed by the implementation or dataset. Moreover, receiving the DC offset does not establish that a classifier relies on it. Therefore, the $96$ papers represent an upper bound on the techniques potentially affected. Nevertheless, the experiments of Sect.~\ref{sec:literature} demonstrate that eleven of the thirteen evaluated classifiers whose publications do not mention the DC offset are susceptible to its manipulation, while the remaining two remove it by subtracting the mean of their input.
We further investigate whether existing research considers the possibility of modifying the DC offset. Among the $181$ papers that mention it, $166$ discuss it as an impairment of radio hardware. Specifically, $101$ only list it among hardware imperfections, $45$ exploit it as a fingerprinting feature, $17$ remove it at the receiver, and three consider transmitters that deliberately set its value. Overall, $151$ of these $166$ papers ($91\%$) treat the DC offset as an immutable characteristic of the transmitter. Among the remaining $15$, only three consider its modification against an identification system, while the others discuss its deliberate configuration, previous manipulation techniques, or hardware calibration. Finally, $299$ of the $923$ papers ($32\%$) contain at least one statement describing radio fingerprints as difficult or impossible to forge, modify, or reproduce.

\begin{figure}[t]
 \centering
 \includegraphics[width=.7\columnwidth]{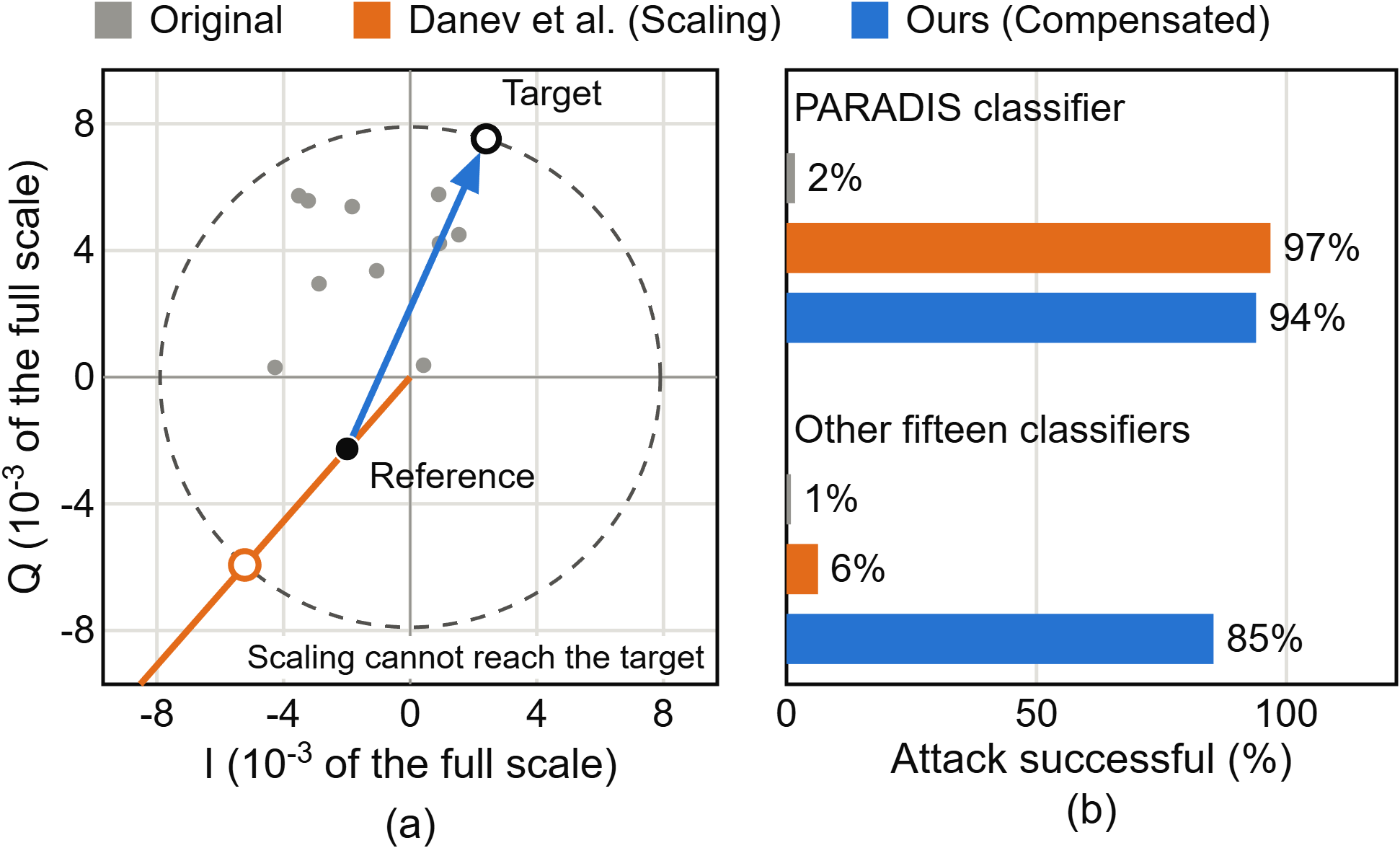}
 \caption{
 Comparison between constellation scaling (Danev et al.~\cite{danev2010attacks}) and DC offset compensation. (a) Displacement of the DC offset in the complex plane. (b) Fraction of frames classified as the target under the different conditions.
 }
 \label{fig:danev}
\end{figure}

{\bf Comparison with Danev et al.} The work most closely related to ours is the one of Danev et al.~\cite{danev2010attacks}, which modifies the I/Q origin offset to impersonate a transmitter. However, their approach scales the transmitted constellation, thereby modifying the magnitude of the DC offset relative to the signal without independently controlling its phase. Consequently, the DC offset can only move along the line connecting its original position to the origin, whereas our compensation introduces an arbitrary complex displacement. Figure~\ref{fig:danev}(a) illustrates this distinction on our dataset. Considering all $132$ possible transmitter-target pairs, scaling as per Danev et al. brings the DC offset within one standard deviation of the target in at most eight cases. Moreover, the magnitude of the DC offset alone provides less discriminative information than its complete complex value. Using the statistical test of Sect.~\ref{sec:statid}, we obtain a median identification accuracy of $0.791$ when considering only the magnitude, compared with $0.9915$ when considering both components. We further compare the two techniques in Fig.~\ref{fig:danev}(b) using the classifiers of Sect.~\ref{sec:literature}. To this aim, we apply both the scaling and the compensation in software to the recordings without compensation. PARADIS~\cite{brik2008paradis}, which considers only the magnitude of the I/Q origin offset, assigns $0.97$ of the scaled frames to the target, consistently with the results in~\cite{danev2010attacks}. Conversely, the other fifteen classifiers that retain the DC offset assign only $0.06$ of the scaled frames to the target, compared with $0.85$ when we apply our complex compensation.
Moreover, scaling as per~\cite{danev2010attacks} also introduces substantial changes in signal amplitude. Reproducing the magnitude of the target DC offset would exceed the full scale of the DAC in seven of the twelve considered pairs and reduce the signal amplitude by $4$ to $18$~dB in four others. When we constrain scaling to the available dynamic range, the balanced accuracy of the sixteen classifiers remains between $0.70$ and $0.98$ on average, i.e., close to the values $0.73$ to $1.00$ measured with no manipulation, compared with $0.50$ to $0.65$ obtained under complex compensation. Scaling succeeds for only one transmitter-target pair, at the cost of a $17$~dB reduction in signal amplitude. Conversely, our compensation requires at most \mbox{$1.1\%$} of the full scale and does not introduce a measurable degradation in communication performance.

{\bf Threats to Validity.}
We demonstrate hardware-level compensation on twelve transmitters of the same model, observed by a single receiver. To assess the dependence of our findings on the hardware, we extend the classifier evaluation through software compensation to the ORACLE dataset, collected with radios of a different model, obtaining consistent results. Note that the DC offset is not specific to software-defined radios: commercial devices exhibit it as well~\cite{brik2008paradis}.
Moreover, the effectiveness of the compensation depends on whether the classifier preserves the DC offset. We investigate this aspect by evaluating eighteen classifiers with different architectures and input representations, and by repeating the evaluation after explicitly removing the DC offset. Note that we evaluate our own implementations of the classifiers, adapted to our frames, and not the original systems. Where we relied on the code released by the authors~\cite{jian2020deep,shen2022towards,su2026prototype}, our implementation follows it; otherwise, it follows the description in the paper.
Finally, our literature analysis relies on the descriptions provided in published papers, which may omit relevant implementation details. To mitigate this limitation, we manually inspect $31$ papers, correct the identified systematic errors, and distinguish between techniques that potentially preserve the DC offset and those experimentally demonstrated to rely on it.

{\bf Implications.} Our findings indicate that the contribution of the DC offset should be explicitly considered when designing and evaluating RFFI classifiers. We recommend three measures. (i) Remove the DC offset independently from each received frame, preferably before equalization, since an equalizer trained on samples containing the DC offset may preserve its influence in the resulting features. Scaling the signal or subtracting a mean computed over the entire dataset is insufficient to eliminate the transmitter-specific offset. (ii) Report identification accuracy both with and without the DC offset, to quantify the contribution of this impairment to classification performance. (iii) Evaluate classifiers against transmitters that deliberately modify their DC offset, rather than assuming that its hardware origin makes it difficult to reproduce.
Note that these measures prevent the specific manipulation demonstrated in this paper, but do not establish resistance to impersonation through other hardware impairments, such as carrier frequency offset, whose reproduction has already been investigated in the literature~\cite{danev2010attacks,albousayri2026replicating}.

\section{Conclusion}
\label{sec:conclusion}

In this paper, we investigated the role of the DC offset in RFFI, focusing on its discriminative capability, its controllability by the transmitter, and its influence on existing classifiers. Our experiments demonstrated that the DC offset alone can accurately distinguish transmitters, but can also be deliberately modified to reproduce that of another device without degrading communication performance. Moreover, we showed that most of the eighteen evaluated RFFI classifiers heavily rely on this impairment, even when their original publications do not explicitly consider it. Removing the DC offset prevents the demonstrated manipulation, but substantially reduces the identification accuracy of many classifiers. These findings highlight the importance of explicitly removing the DC offset from received signals, reporting identification accuracy both with and without this impairment, and evaluating classifiers against its deliberate manipulation. Future work will investigate the discriminative capability of the remaining hardware impairments.

\bibliographystyle{ACM-Reference-Format}
\bibliography{main}

\appendix
\section{Stability of the DC Offset}
\label{app:stability}
In this appendix, we investigate the stability of the DC offset across different modulation orders and over time, providing additional evidence for the results discussed in Sect.~\ref{sec:collection}.

We first evaluate whether the modulation order affects the DC offset of a transmitter. To this aim, we compare the average DC offset $\hat{c}_f$ across the six recordings of each transmitter. Considering the eleven transmitters whose DC offset exceeds $0.1\%$ of the DAC full scale, the average values across modulation orders differ by at most $\pm0.08$~dB in magnitude and $\pm0.7^\circ$ in phase. We ran a Friedman test~\cite{pereira2015_friedman} with transmitters as blocks, and the results reveal no statistically significant difference ($p=0.95$). Moreover, considering all twelve transmitters, device identity accounts for $99.69\%$ of the variance of the complex DC offset, while modulation order accounts for only $0.02\%$. These results indicate that the average DC offset is largely independent of the modulation order.

\begin{figure}[t]
 \centering
 \includegraphics[width=.9\columnwidth]{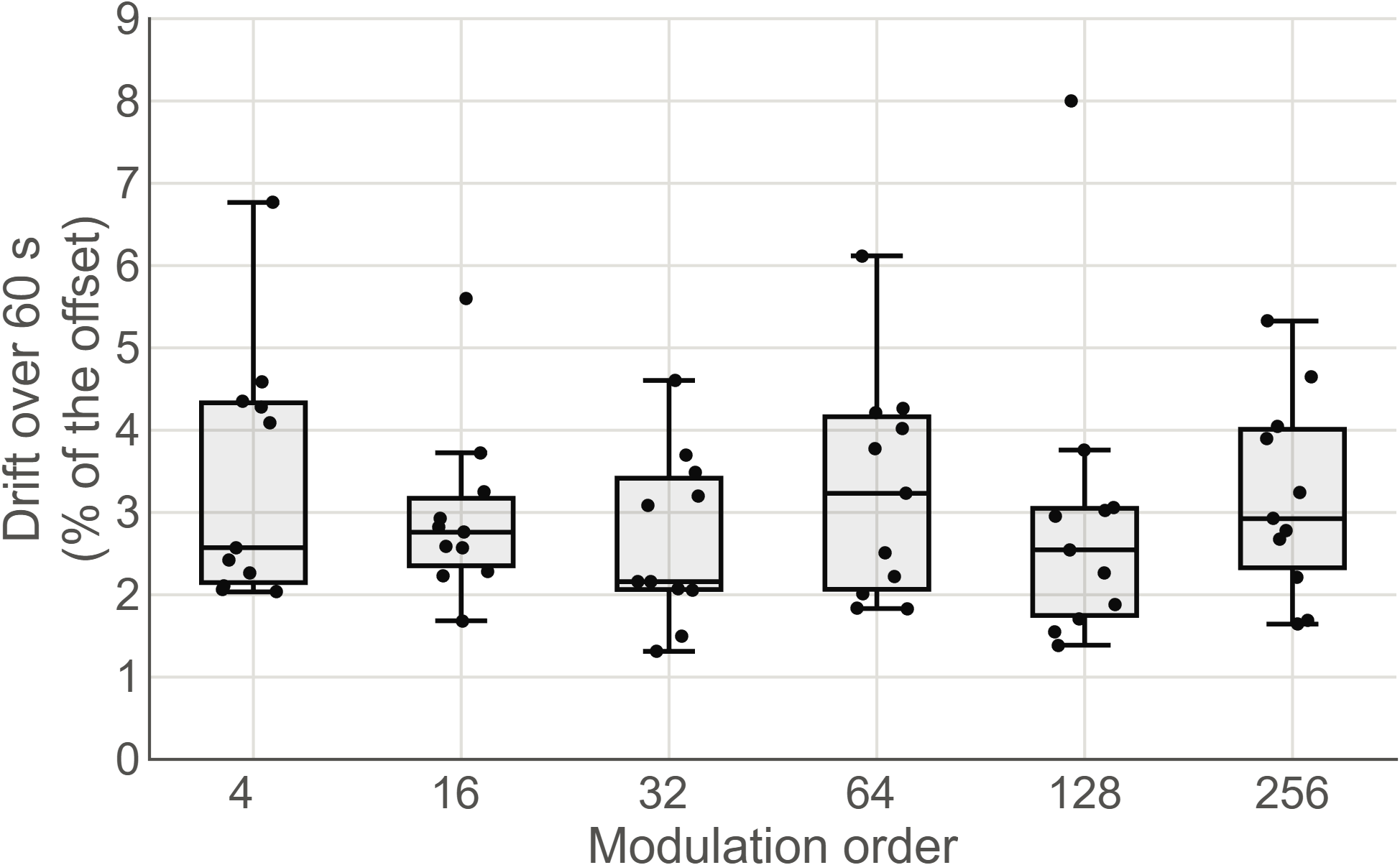}
 \caption{
 Relative change of the DC offset over $60$~s across modulation orders. Dots: individual recordings; boxes: quartiles and median; whiskers: values within $1.5$ times the interquartile range.
 }
 \label{fig:prop:m}
\end{figure}

We then investigate short-term variations within individual recordings. Figure~\ref{fig:prop:m} reports the relative change in the DC offset over intervals of $60$~s, computed as the root mean square difference between two averages of $\hat{c}_f$ over $2$~s, separated by $60$~s, after removing the contribution of estimation noise. We exclude transmitter TX12, whose DC offset is too small for relative variations to be meaningful. Across the remaining $66$ recordings, the median change is $2.8\%$, with a maximum of $8.0\%$. The median values across modulation orders range between $2.2\%$ and $3.2\%$, without a systematic trend. The Friedman test with transmitters as blocks confirms that these differences are not statistically significant ($p=0.20$). Therefore, the short-term variability of the DC offset is also largely independent of the modulation order.

\begin{figure}[t]
 \centering
 \includegraphics[width=.9\columnwidth]{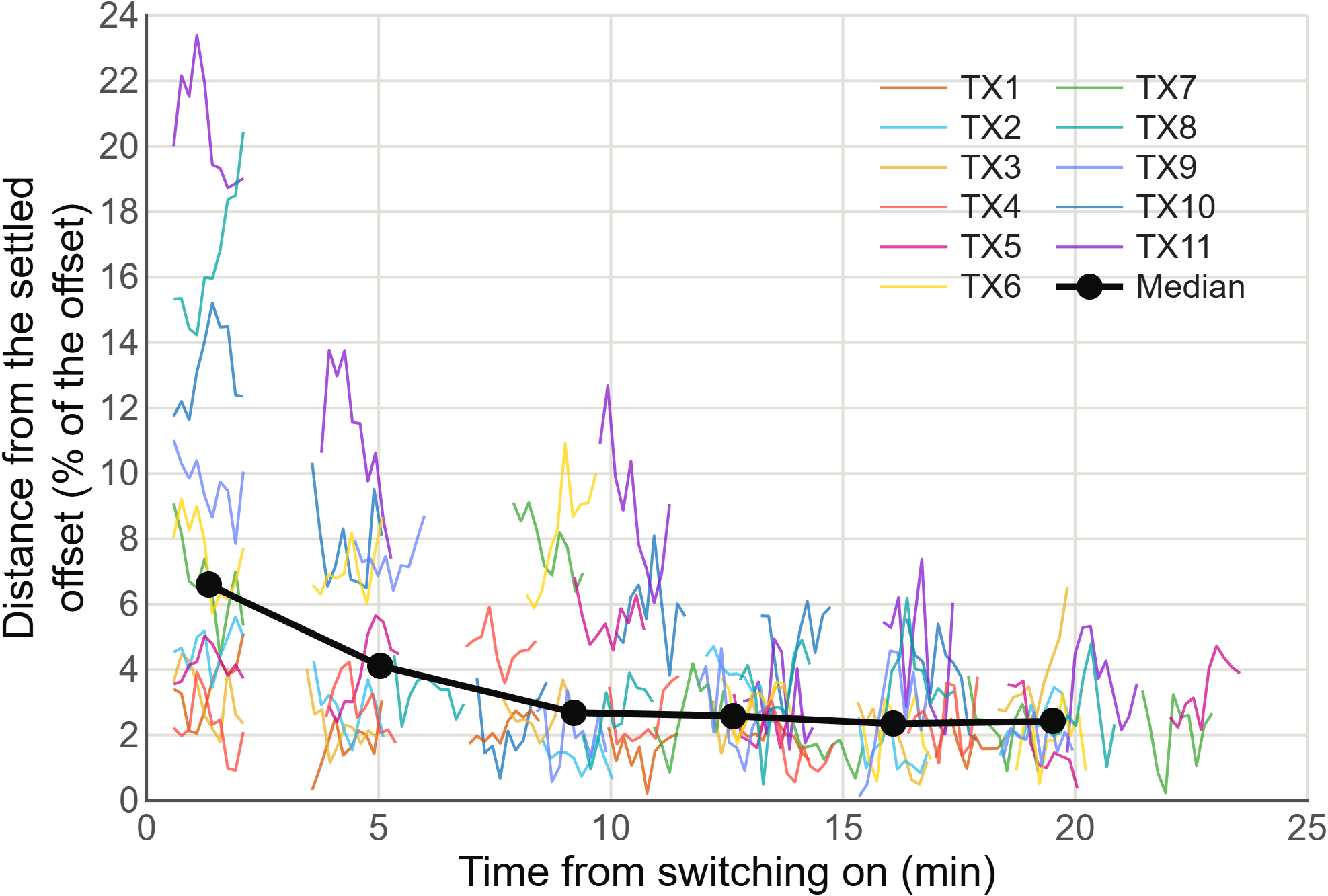}
 \caption{Relative variation of the DC offset from its settled value after transmitter activation. Colored lines: individual transmitters; black line: median across transmitters.
 }
 \label{fig:prop:session}
\end{figure}

Finally, we investigate the temporal evolution of the DC offset after the transmitter is switched on. Figure~\ref{fig:prop:session} reports the relative distance between the average DC offset measured over consecutive $10$~s intervals and its settled value, defined as the average over the last three recordings of each transmitter. We consider the same eleven transmitters and analyze their DC offsets across all six recordings of each measurement session. During the first recording, corresponding to approximately the first two minutes, the DC offset differs from its settled value by $6.6\%$ in median, reaching $23\%$ for individual transmitters. This difference decreases to $4.1\%$ after five minutes and stabilizes around $2.5\%$ after nine minutes, consistently with the variability observed within individual recordings.
The Friedman test confirms significant differences among the six recordings ($p=0.0016$), while no significant differences are observed when excluding the first recording ($p=0.11$). We obtain the same trend when considering only the last recording as the reference. Moreover, the observed variation is not caused by the modulation order, since six measurement sessions start with 4-QAM and the other six with 256-QAM. These results indicate that the initial variation is primarily associated with transmitter warm-up, after which the DC offset remains stable within a few percent throughout the measurement session.

\section{Population Model}
\label{app:population}

In this appendix, we derive the statistical model used in Sect.~\ref{sec:statid} to estimate how the discriminative capability of the DC offset changes with the number of transmitters. The model considers the variability of the DC offset estimates within each transmitter and the distribution of DC offsets across transmitters of the same model.

\begin{figure}[t]
 \centering
 \includegraphics[width=.9\columnwidth]{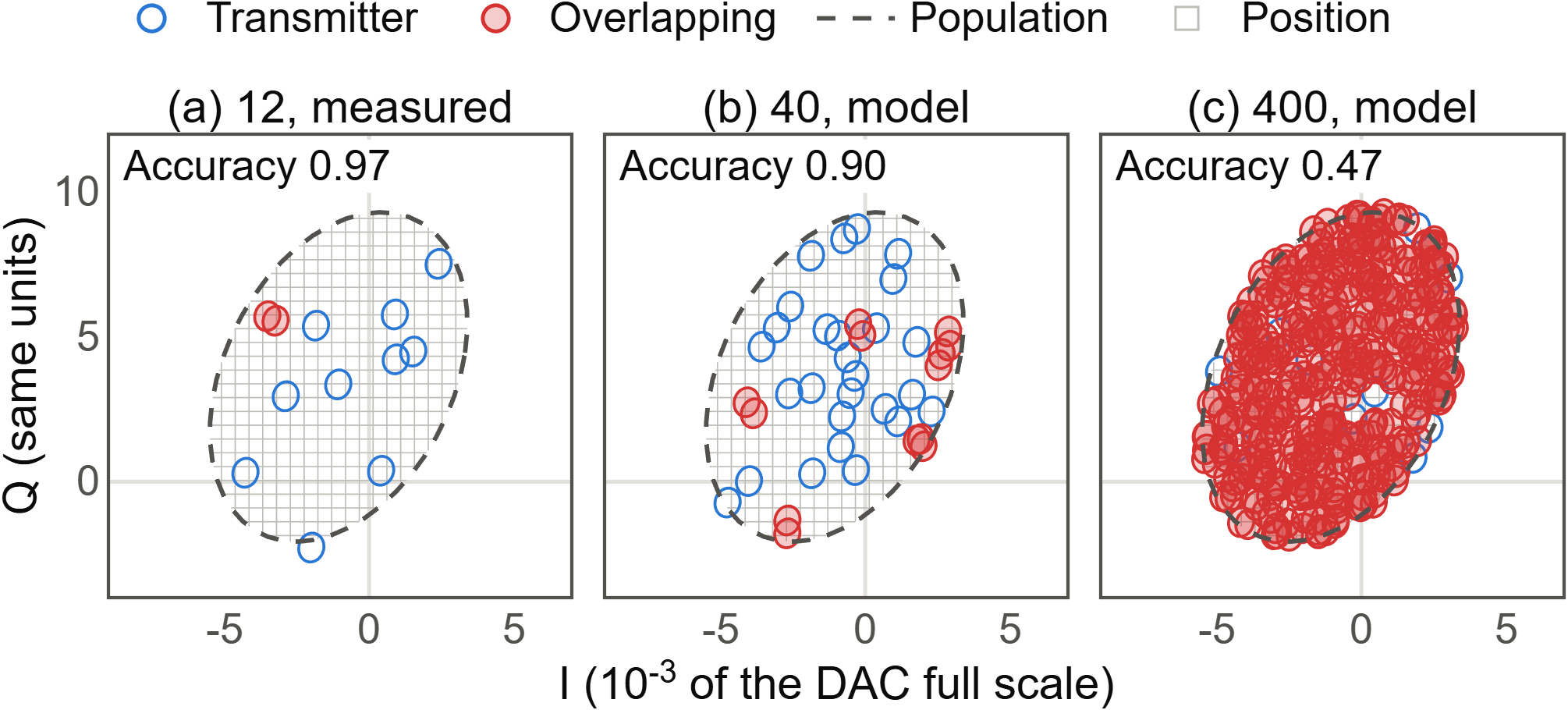}
 \caption{Distribution of DC offsets for (a) twelve measured transmitters and simulated populations of (b) $40$ and (c) $400$ transmitters. Ellipses: $95\%$ of frame estimates, filled when overlapping; dashed ellipse: transmitter population; grid: $\kappa=330$ distinguishable positions.
 }
 \label{fig:capacity:model}
\end{figure}

{\bf Statistical Model.} We model the frame-level estimates of each transmitter through a bivariate Gaussian distribution centered on its DC offset. Its covariance accounts for both the frame noise and the drift introduced in Sect.~\ref{sec:statid}, with standard deviations $\sigma_{\mathrm{t}}=0.176$ and $0.205$ along the two principal axes, expressed in units of $10^{-3}$ of the DAC full scale. We verify this assumption on our $72$ recordings: the ellipses corresponding to $95\%$ of the probability mass contain between $94.7\%$ and $96.0\%$ of the measured frames.
We then model the DC offsets of different transmitters as independent samples from a uniform distribution over the dashed ellipse of Fig.~\ref{fig:capacity:model}. We adopt this assumption because twelve transmitters are insufficient to reliably characterize the shape of the underlying population, while a uniform distribution allows us to derive the identification probabilities from geometric relationships. To assess its impact, we also consider a Gaussian population with the same spread. Both models predict an identification accuracy above $0.9$ up to approximately $40$ transmitters, while appreciable differences emerge only for larger populations.

{\bf Identification Accuracy.} We characterize the discriminative capability of the DC offset through the ratio between two areas. The first, $E_{\mathrm{p}}$, represents the region occupied by the transmitter population, corresponding to the dashed ellipse in Fig.~\ref{fig:capacity:model}. From its principal semi-axes, we obtain $E_{\mathrm{p}}=\pi\cdot3.95\cdot6.04=74.9$, in units of $10^{-6}$ of the squared DAC full scale. The second area, $E_{\mathrm{t}}$, represents the effective region associated with the probability of confusing two transmitters. For two Gaussian distributions with the same covariance, separated by a distance $\delta$ and with standard deviation $\sigma_{\mathrm{t}}$ along the direction connecting their means, the probability of assigning a frame to the wrong transmitter is $\Phi(-\delta/2\sigma_{\mathrm{t}})$, where $\Phi$ is the standard Gaussian cumulative distribution function. Integrating this probability over the possible positions of the second transmitter gives $E_{\mathrm{t}}=2\pi\cdot0.176\cdot0.205=0.227$, in the same units. 
We define $\kappa=E_{\mathrm{p}}/E_{\mathrm{t}}=330$ as the effective number of distinguishable DC offset positions within the population, illustrated by the grid in Fig.~\ref{fig:capacity:model}. Assuming a uniform population, the probability that a frame is incorrectly assigned to another randomly selected transmitter follows Eq.~\ref{eq:cap:pe}:
\begin{equation}
p_{\mathrm{e}}=\frac{E_{\mathrm{t}}}{E_{\mathrm{p}}}=\frac{1}{\kappa}.
\label{eq:cap:pe}
\end{equation}

For our measurements, we obtain $p_{\mathrm{e}} \approx 3 \cdot 10^{-3}$, which is consistent with the value of $2.9\times10^{-3}$ obtained through simulation. The small difference originates from transmitters near the boundary of the population, which have fewer neighboring positions that can lead to misclassification.

Considering $N_{\mathrm{tx}}$ transmitters, a frame is correctly identified when it is not confused with any of the other $N_{\mathrm{tx}}-1$ devices. Assuming independent confusion events, the expected identification accuracy follows Eq.~\ref{eq:cap:acc}:
\begin{equation}
A(N_{\mathrm{tx}})=(1-p_{\mathrm{e}})^{N_{\mathrm{tx}}-1}\approx1-\frac{N_{\mathrm{tx}}-1}{\kappa},
\label{eq:cap:acc}
\end{equation}
where the approximation holds as long as $N_{\mathrm{tx}}\ll\kappa$.  Therefore, the expected identification accuracy decreases approximately linearly with the number of transmitters when the population is small relative to $\kappa$.

{\bf Probability of Overlap.} We further investigate the probability that two transmitters exhibit DC offsets that cannot be reliably distinguished. We define two transmitters as overlapping when the statistical test identifies them with an accuracy below $0.9$. For two Gaussian distributions with equal covariance, the identification accuracy is $\Phi(\delta/2\sigma_{\mathrm{t}})$, which falls below $0.9$ when $\delta<2.56\sigma_{\mathrm{t}}$.
Consequently, the region in which another transmitter overlaps with a given one is an ellipse whose semi-axes are $2.56$ times the corresponding standard deviations. Its area is $2.56^2/2\approx3.3$ times $E_{\mathrm{t}}$. Considering a uniform population model, the probability that two randomly selected transmitters overlap is therefore $p_{\mathrm{o}}=3.3/\kappa=0.01$.
We then estimate two probabilities: (i) the probability $P_{\mathrm{tx}}$ that a given transmitter overlaps with at least one of the other $N_{\mathrm{tx}}-1$ devices; and (ii) the probability $P_{\mathrm{pair}}$ that at least one pair overlaps within the entire population. Assuming independent overlap events, we obtain Eq.~\ref{eq:cap:ovl}:
\begin{equation}
\begin{aligned}
P_{\mathrm{tx}}&=1-(1-p_{\mathrm{o}})^{N_{\mathrm{tx}}-1},\\
P_{\mathrm{pair}}&\approx1-(1-p_{\mathrm{o}})^{N_{\mathrm{tx}}(N_{\mathrm{tx}}-1)/2}.
\end{aligned}
\label{eq:cap:ovl}
\end{equation}

The second expression follows the same approximation used in the birthday problem, considering all possible transmitter pairs. 

Figure~\ref{fig:capacity:model} illustrates the model for our twelve transmitters and for populations of $40$ and $400$ devices. As the number of transmitters increases, their DC offsets occupy progressively closer positions within the same region. Accordingly, approximately one-third of the transmitters overlap with another device when the population contains $40$ transmitters, while almost all transmitters overlap when it contains $400$ devices.
Finally, we obtain the results of Fig.~\ref{fig:capacity} through Monte Carlo simulations, which account for the boundaries of the population neglected in the analytical approximations. The simulations also confirm the estimated overlap probability $p_{\mathrm{o}}=0.01$.

\section{Experimental Validation of DC Offset Compensation}
\label{app:verification}

We experimentally verify the relationship $c'=c+d$ (Eq.~\ref{eq:cprime}) on our hardware, investigating whether the applied digital compensation produces the expected change in the transmitter DC offset. 
To this aim, we consider transmitter TX11 with 16-QAM modulation and collect $38$ recordings of $20$~s: (i) $16$ with compensation values $d$ distributed over two circles of radii $0.005$ and $0.011$, considering eight phases each; (ii) $12$ with compensation values selected to reproduce the DC offsets of other transmitters; and (iii) $10$ without compensation ($d=0$).
We model the measured DC offset as $c'=c_0+a\,d+b\,d^{*}$, accounting for a linear drift of $c_0$ over time. According to Eq.~\ref{eq:cprime}, the expected coefficients are $a=1$ and $b=0$. Deviations of $a$ from unity would indicate a gain or phase rotation between the digital samples and the mixer, while a nonzero value of $b$ would indicate an imbalance between the I and Q components.
The fitted model yields $|a|=1.001$, with a phase of $-0.2^\circ$, and $|b|=0.005$. Both coefficients differ from their expected values by less than twice their standard error ($0.003$), while the \ac{RMS} residual is $0.11\times10^{-3}$ of the DAC full scale. These results confirm that the applied compensation modifies the DC offset consistently with Eq.~\ref{eq:cprime}, without measurable gain, phase, or I/Q imbalance effects.

We further investigate whether the same compensation applies across modulation orders. We collect one recording for each of the six modulation orders, from 4-QAM to 256-QAM, while keeping $d$ unchanged. The measured DC offsets differ from the desired value $c^\star$ by $0.06\times10^{-3}$ to $0.28\times10^{-3}$ of the DAC full scale, consistently with the drift observed within a measurement session (Sect.~\ref{sec:statid}). Therefore, the compensation remains effective across modulation orders, as expected from its application after the scaling factor $s_M$.

%

\end{document}